\pdfoutput=1
\documentclass[onecolumn,aps,notitlepage,showpacs,preprintnumbers,amsmath,amssymb,superscriptaddress]{revtex4-1}
\usepackage{bm}
\usepackage{amsmath}
\usepackage{amssymb}
\usepackage{graphicx}
\usepackage{hyperref}
\hypersetup{
    colorlinks,
    citecolor=blue,
    filecolor=black,
    linkcolor=blue,
    urlcolor=blue,
    pdftitle={NEGF Method for Transport in Devices with Superconducting Elements},
    pdfauthor={Bhaskaran Muralidharan and Supriyo Datta}
}

\begin{document}

\title{NEGF Method for Transport in Devices with Superconducting Elements}

\author{Bhaskaran Muralidharan}
\affiliation{Department of Electrical Engineering, Indian Institute of Technology Bombay, Powai, Mumbai 400076, India}
\author{Supriyo Datta}
\affiliation{Elmore Family School of Electrical and Computer Engineering, Purdue University, West Lafayette, IN 47907, USA}

\date{December 17, 2026}
\begin{abstract}
The non-equilibrium Green's function (NEGF) technique has cemented itself as a staple for nanoscale device modeling, from fundamental device physics to applied engineering. Interestingly, the same basic framework can be used even for devices that incorporate superconducting elements. Such devices are currently a very active area of research, especially those involving topological superconductivity and possible Majorana modes. This tutorial provides an introduction to the non-trivial extensions needed to adapt the standard NEGF technique to this exciting new class of devices.

\end{abstract}

\maketitle

\section{Introduction}

\begin{figure}[b!]
\centering
\includegraphics[width=5.5in]{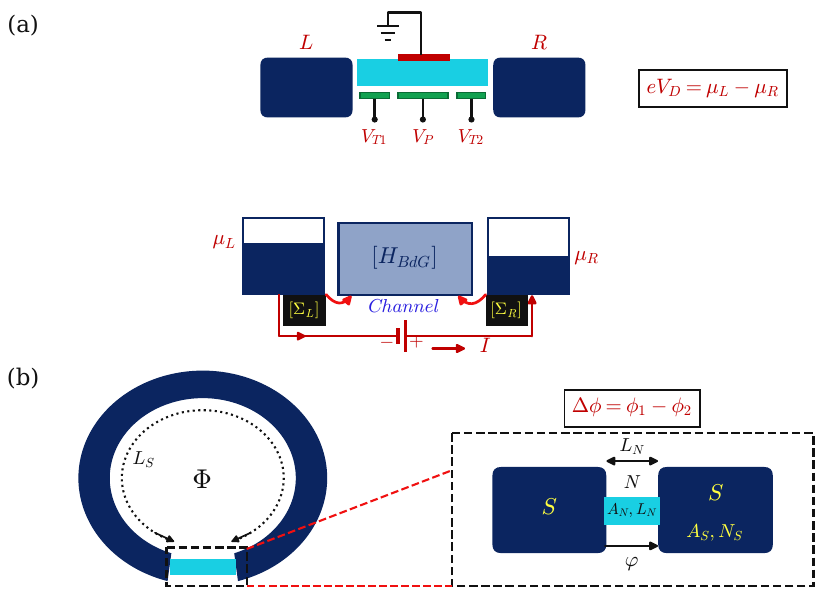}
\caption{Types of relevant superconducting hybrid systems: (a) the N-S-N setup, and (b) the S-N-S setup. In both cases, $S$ refers to the superconducting part and $N$ to the normal part. A special case of the SNS setup is the SIS system, where the two superconductors are separated by a thin insulator, giving rise to the Josephson effect.}
\label{fig2}
\end{figure}

Recent developments in quantum technology have led to a wave of activity in the area of quantum hybrid systems \cite{hybrid_Q}, specifically those utilizing superconducting elements. These hybrid systems are envisioned for a variety of applications ranging from quantum sensing to quantum computing. An application of great interest is the development of superconducting hybrid systems for the realization of topological superconductivity \cite{Prada,Marra} that supports special kinds of states called Majorana bound states or Majorana zero modes. These states, if conclusively realized, could form the building blocks of what is known as topological quantum computing \cite{Nayak}, providing a pathway towards fault-tolerant quantum computing. We believe that the non-equilibrium Green's function (NEGF) method can provide a versatile framework for the analysis and design of such hybrid devices that incorporate superconducting elements, and this tutorial aims to provide an introduction to the necessary extensions.

The NEGF method combines the Keldysh formalism of many-body physics with the Landauer approach of mesoscopic physics \cite{camsari2020nonequilibrium} and has been widely adopted in both academic research \cite{ATK} and computer-aided design tools by companies at the forefront of semiconductor technology \cite{Gerhard}. The adaptation of the NEGF formalism for superconducting hybrid systems began in the 1990s when there was great interest in mesoscopic superconductivity \cite{Bagwell_1,Bagwell_2,Bagwell_3,Samanta,Yeyati,Yeyati_SCF}. Since the early 2010s, due to many experimental developments, the field has witnessed renewed interest.
Figure \ref{fig2} elaborates on the types of superconducting hybrid setups that are of current interest.

In Fig.~\ref{fig2}(a), we show the N-S-N (NSN) setup, in which the superconducting segment is sandwiched between two normal contacts. In this situation, a voltage is applied across the normal contacts and one typically explores the conductance spectroscopy of the superconducting system. Modifications of this setup can lead to many interesting applications. In Fig.~\ref{fig2}(b), we show the S-N-S (SNS) setup, in which the normal region is sandwiched between two superconducting contacts. In such a setup, it is possible to drive a dc current by applying a phase gradient, typically via a magnetic flux through the ring structure shown in the left panel. This is called the dc Josephson effect. It is also possible to apply a voltage bias along with this, giving rise to the ac Josephson effect, which will not be considered in this tutorial. For the voltage-driven configuration, we also show a schematic of the corresponding NEGF model, which we will describe next.

This paper is organized as follows. In Sec.~\ref{sec:negf}, we describe the BdG Hamiltonian in its various Nambu representations, along with the NEGF equations and the current operator in Nambu space. In Sec.~\ref{sec:voltage}, we apply the formalism to voltage-driven transport across N-S and N-S-N structures, including Majorana modes in the Kitaev chain and the Rashba nanowire. In Sec.~\ref{sec:josephson}, we turn to phase-driven transport and the Josephson effect in S-I-S and S-N-S structures. In Sec.~\ref{sec:hybrid}, we discuss hybrid structures with quantum dots that are of current interest, and we conclude in Sec.~\ref{sec:conclusions}.

\section{The NEGF technique}
\label{sec:negf}
\begin{figure}[b!]
\begin{centering}
\includegraphics[width=5.5in]{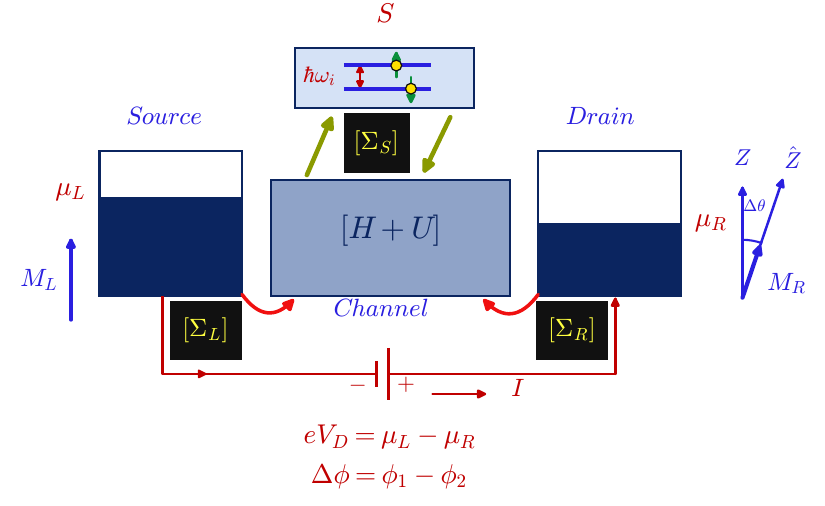}
\caption{The current state-of-the-art in the NEGF formalism adaptation, which includes the effects of the contacts and their magnetization via the self energies $\Sigma_L$ and $\Sigma_R$, and scattering effects in the channel captured via the scattering self energy $\Sigma_S$. Typically the ``device region'' is described via the Hamiltonian with the charging term, $H+U$. In the ballistic limit, the contact self energies suffice. In the non-magnetic case, one can further neglect the contact magnetizations. One can drive the system by applying a combination of a voltage, a thermal bias (not shown), and specifically in the case of superconducting contacts, a phase gradient.}
\label{fig1}
\end{centering}
\end{figure}

The NEGF technique \cite{Jauho_book,Datta_Green} has undergone tremendous cross-disciplinary advances and is now not only a staple for device modeling in the engineering community  \cite{camsari2020nonequilibrium}, but also within the physics and materials science community as an enabling platform for understanding complex transport signatures. In Fig.~\ref{fig1}, we detail a typical schematic of the current state-of-the-art framework, which includes the contacts, and their magnetization where relevant, via the self energies $\Sigma_L$ and $\Sigma_R$, and scattering effects in the channel captured via the scattering self energy $\Sigma_S$. Typically the ``device region'' is described via the Hamiltonian $[H]$ with the charging term $[U]$. In the ballistic limit, the contact self energies suffice. In the non-magnetic case, one can further neglect the contact magnetizations. One can drive the system by applying a combination of a voltage, a thermal bias (not shown), and specifically in the case of superconducting contacts, a phase gradient. The NEGF method provides a systematic computational framework for arbitrary geometries \cite{Yeyati} including unconventional pairing \cite{Samanta}, topological superconductors, and other complex structures.

\subsection{Hamiltonian}

\subsubsection{BdG Hamiltonian}
The Bardeen-Cooper-Schrieffer (BCS) theory was the first microscopic description of the ground state of the superconductor, following which Bogoliubov formulated a convenient mathematical framework in terms of quasi-particles to describe setups that feature superconductors coupled with normal systems. A nice description of the basics can be found in many classic textbooks, such as the one by de Gennes \cite{deGennes}. We will directly start with the description of the equivalent Hamiltonian that can be used to model setups featuring superconductors. Transport in superconducting hybrid setups requires a detailed elaboration of the so-called Bogoliubov-de Gennes (BdG) method, whose centerpiece is the BdG Hamiltonian \cite{deGennes}.

The most important quantity to note is the pairing term in superconductors, which is rather unusual compared to other terms involving Coulomb interaction, which are usually ``charge density like'', resembling $\langle \psi_{i}^{\dagger} \psi_j \rangle$, where $i,j$ can represent a combination of quantum state and spin. However, due to the Cooper pairing process that makes a normal metal superconducting below the critical temperature, one has anomalous terms of the kind $\langle \psi_{i}^{\dagger} \psi_j^{\dagger} \rangle$, which necessitates new tricks. A detailed second-quantized derivation is given in various references, but here we will just describe how we use it.
 \begin{figure}[b!]
\centering
\includegraphics[width=5.5in]{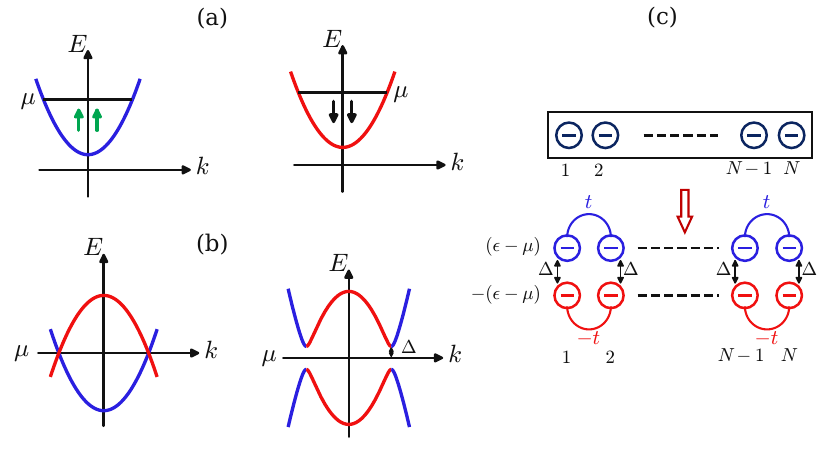}
\caption{The BdG Hamiltonian forms the centerpiece of all calculations. (a) A non-magnetic metallic system in the bulk is typically represented by identical dispersion relations for the up-spin (blue) and the down-spin (red) bands filled up to the electrochemical potential $\mu$. (b) In the BdG representation, the up-spin band is kept intact but translated to $\mu=0$ and the down-spin band is flipped, and also translated to $\mu=0$. The transformed bands develop a gap when the pairing potential is added, and the states develop a mix of electron and hole character. (c) Lattice models for finite device structures. Here, each site can be decomposed into two sub-lattices, one for the up-spin electron and the other for the down-spin hole.}
\label{fig3}
\end{figure}

 We start with the continuum models, wherein $i \rightarrow k \uparrow$ and $j \rightarrow -k \downarrow$. In Fig.~\ref{fig3}(a), we show the band structure, $E(k)$. Assuming a metallic system, one has the up-spin and down-spin bands filled up to the Fermi level, designated by the electrochemical potential $\mu$. Having separated the up- and down-spin bands, just like we do in magnetic systems, we perform a ``hole'' transformation on the down-spin band.  In this sense, the down-spin band $k \downarrow$ is flipped and, just like in basic semiconductor physics, the down-spins are now represented by the unfilled particles or holes. This band flip, which may seem like a ``sleight of hand'', is actually legitimate and simply comes from the particle-hole transformation, that is, converting the down-spin electron to its hole, $\psi_{-k \downarrow}^{\dagger} \rightarrow \psi_{-k \downarrow}$. The Hamiltonian now looks like a $2 \times 2$ matrix in $k$-space, with two dispersion relations that get coupled due to the pairing term $\Delta_k$,
\begin{equation}
H_k =\begin{pmatrix}
(\epsilon_k - \mu) & \Delta_k \\
\Delta_k^{*} & - (\epsilon_k - \mu)
\end{pmatrix},
\label{Hk}
\end{equation}
where $\epsilon_k = \frac{\hbar^2 k^2}{2m}$.

This is called the Bogoliubov-Valatin transformation. When we have a normal metallic system, where $\Delta_k=0$, this transformation is just a redundant mathematical trick. However, it will prove useful when a superconductor with $\Delta_k \neq 0$ is present, mixing the electrons and holes and opening the gap. In this context, the net picture can be depicted via the bands shown in the right panel of Fig.~\ref{fig3}(b).

We now turn our attention to the description of the lattice within a tight-binding framework. After all, our calculations are done on finite structures, which are the primary focus here. In the 1-D lattice model, just as one does for spintronic systems, we divide each site into an up-spin electron and a down-spin hole, and since the down-spin sector is a ``hole'', the energies come with the negative sign. In this sense, the on-site component of the Hamiltonian on a site $i$ is given as
\begin{equation}
[\alpha]_{i,i} =\begin{pmatrix}
(\epsilon_i - \mu) & \Delta \\
\Delta^{*} & - (\epsilon_i - \mu)
\end{pmatrix},
\label{alpha}
\end{equation}
and the off-diagonal hopping component is given by
\begin{equation}
[\beta]_{i,i+1} =\begin{pmatrix}
t & 0 \\
0 & -t
\end{pmatrix},
\label{beta}
\end{equation}
where $t$ is the hopping matrix element in the 1-D lattice. In a similar fashion, one can extend this to higher-dimensional lattices.

It is worth noting that the general definition of the BdG Hamiltonian, given later in \eqref{BdG_2}, is in the composite electron-hole basis, while the ``site basis'' was used above to define the $[\alpha]$ and $[\beta]$ matrices. In the composite basis, any matrix $[A]$ is reorganized in a block form as
\begin{equation}
[A] = \begin{pmatrix} [A^{ee}] & [A^{eh}] \\ [A^{he}] & [A^{hh}] \end{pmatrix},
\label{Block}
\end{equation}
where each block is now $N \times N$ and the superscripts $e$ and $h$ represent the electron and hole indices, respectively. The Green's function, self energies, correlation matrices, etc., will all have this block form. This form helps us to gain analytical insight into the calculations, while the actual coding may be done in any convenient representation.

\subsubsection{The Nambu spinor}
The solutions of the two-component Hamiltonians are also spinors, but of a special kind. The up-spin part remains ``electron-like'' and the down-spin part becomes ``hole-like''. This is referred to as the Nambu spinor, represented as $\psi_k^{\dagger} = \begin{pmatrix}c_{k \uparrow}^{\dagger} & c_{-k \downarrow} \end{pmatrix}$, to differentiate it from the usual two-component spinor $\psi_k^{\dagger} =\begin{pmatrix} c_{k \uparrow}^{\dagger} & c_{k \downarrow}^{\dagger} \end{pmatrix}$. In the site basis, one will then have on each site $i$, $\psi_i^{\dagger}  =\begin{pmatrix} c_{i \uparrow}^{\dagger} & c_{i \downarrow} \end{pmatrix}$.

One can use the electron-hole basis representation of the BdG Hamiltonian defined in \eqref{BdG_2} in order to define the Nambu spinor as $\Psi^{\dagger} = \begin{pmatrix} c_{1 \uparrow}^{\dagger} & c_{2 \uparrow}^{\dagger} & \cdots & c_{N \uparrow}^{\dagger} & c_{1 \downarrow} & c_{2 \downarrow} & \cdots & c_{N \downarrow} \end{pmatrix}$, and thereby write the second-quantized Hamiltonian as $\hat{\mathcal{H}} = \Psi^{\dagger} H_{BdG} \Psi $. In the site basis, with the suitably rearranged $H_{BdG}$ matrix, one can similarly use the Nambu spinor $\Psi^{\dagger} = \begin{pmatrix} c_{1 \uparrow}^{\dagger} &  c_{1 \downarrow} & c_{2 \uparrow}^{\dagger} & c_{2 \downarrow} & \cdots & c_{N \uparrow}^{\dagger} & c_{N \downarrow} \end{pmatrix}$ and rewrite the second-quantized Hamiltonian accordingly.

\subsubsection{Spinless Nambu spinor}
\begin{figure}[b!]
\centering
\includegraphics[width=5.5in]{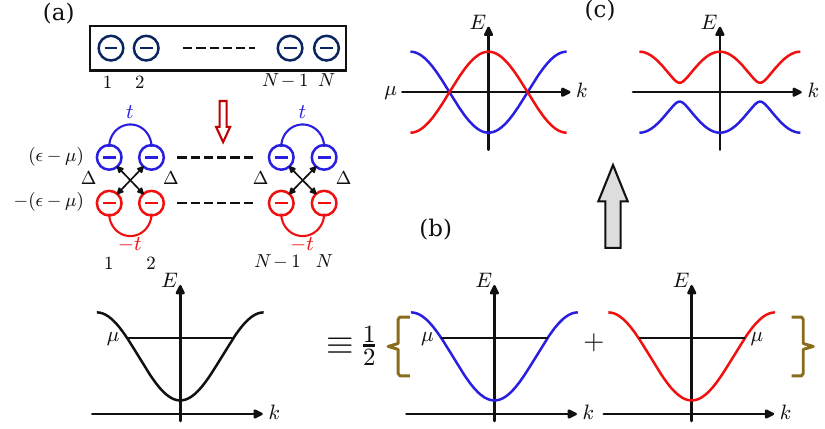}
\caption{The Kitaev model: (a) the lattice comprises a spinless tight-binding model along with a nearest-neighbor superconducting pairing. The electron-hole Nambu space is created by doubling the space on every site such that the modified lattice model can be represented within the BdG framework. (b) A schematic of the momentum space of the lattice model, and (c) the corresponding BdG spectrum without and with the gap.}
\label{fig7}
\end{figure}
Although the above description is the standard BdG Hamiltonian with the corresponding electron-hole Nambu space, it is often necessary to consider other spinors, as we will describe next. The field of topological superconductivity began with a lattice model proposed by Kitaev \cite{Kitaev}. So far, we dealt with s-wave superconductivity, wherein the pairing potential is isotropic and independent of $k$. When p- or d-orbitals are involved, the pairing potential \cite{Samanta} will depend on $k$ in a non-trivial way. While d-wave superconductors exist in nature, naturally occurring p-wave superconductors are yet to be discovered. The Kitaev model ``mimics'' a p-wave superconductor via a spinless lattice model depicted in Fig.~\ref{fig7}. Since it is a spinless model, the pairing occurs between adjacent sites, such that the net Hamiltonian (in second-quantized form) reads
\begin{equation}
\hat{\mathcal{H}}_{KC}= -\sum_{i=1}^{N} \mu_F c_i^{\dagger} c_i -  \sum_{i=1}^{N-1} \left [t \left ( c_i^{\dagger}c_{i+1} +  c_{i+1}^{\dagger} c_i \right )+ \Delta c_i c_{i+1} + \Delta^{*} c_{i+1}^{\dagger} c_{i}^{\dagger} \right ],
\label{eq:Kitaev_Chain}
\end{equation}
where $\mu_F$ represents the on-site energy often modulated by a gate voltage in the experiments that we will cover shortly, $t$ represents the nearest-neighbor hopping amplitude, and $\Delta$ is the superconducting pairing potential between the neighboring sites of the chain that induces the so-called p-wave superconductivity. The operators $c_i^{(\dagger)}$ represent the annihilation (creation) operator for an electron on the $i^{\rm th}$ site.

Offhand, it is not clear how to recast this in the BdG form. But one can quickly rewrite this Hamiltonian in the BdG form with the ``spinless'' Nambu spinor by simply doubling the Hamiltonian \eqref{eq:Kitaev_Chain} and halving the final result as
\begin{equation}
\hat{\mathcal{H}}_{KC}= \frac{1}{2} \Psi^{\dagger} H_{KC}^{BdG} \Psi,
\label{Nambu_Half}
\end{equation}
where $\Psi^{\dagger} = \begin{pmatrix} c_1^{\dagger} & c_1 & \cdots & c_N^{\dagger} & c_N \end{pmatrix}$,
with the BdG Hamiltonian matrix given by
\begin{equation}
[H]_{KC}^{BdG} = \left ( \begin{array}{cccc} \alpha_{K} & \beta_K & 0 & \cdots \\ \beta_K^{\dagger} & \alpha_K & \beta_K & \cdots \\ 0 & \beta_K^{\dagger} & \alpha_K & \cdots \\ \vdots & \vdots & \vdots & \ddots  \end{array} \right ),
\label{eq:TB_BdG}
\end{equation}
where
\begin{equation}
[\alpha_K] = \left ( \begin{array}{cc} -\mu_F & 0 \\ 0 & \mu_F \end{array} \right )
\label{eq:BdG_alpha}
\end{equation}
and
\begin{equation}
[\beta_K] = \left ( \begin{array}{cc}   -t & \Delta \\  -\Delta & t  \end{array}  \right ).
\label{eq:BdG_beta}
\end{equation}
Here, $\Delta$ is taken to be real.
We can now see from Fig.~\ref{fig7}(b) that the band structure without the superconducting pairing is simply the tight-binding band structure of a one-dimensional lattice. This space is then doubled and halved to create two spaces as also shown in Fig.~\ref{fig7}(b). The hole transformation is done on one of them to yield the flipped version (for the red band) as shown in Fig.~\ref{fig7}(c), and the introduction of the superconducting pairing $\Delta$ now opens the gap, as given by the two bands $E_{\pm} = \pm \sqrt{\left(\mu_F+2t\cos(kd)\right)^2 + 4 \Delta^2 \sin^2(kd)}$ for a lattice spacing parameter $d$.
\subsubsection{4-component Nambu spinor}
\begin{figure}[b!]
\centering
\includegraphics[width=5.5in]{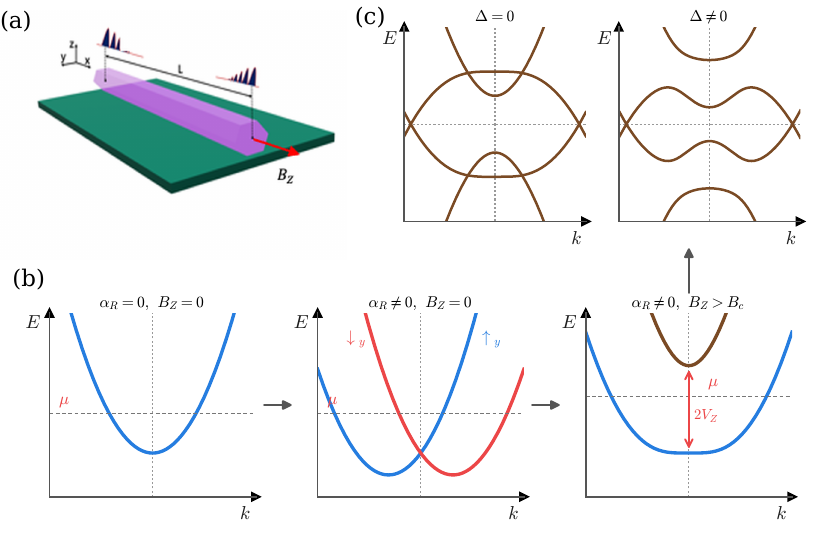}
\caption{The Rashba nanowire model: (a) Schematic of the system, which comprises a Rashba nanowire on top of a superconductor to induce superconductivity into the wire. In addition to this, one adds an in-plane Zeeman magnetic field $B_Z$. (b) Dispersion relations $E(k)$ without superconductivity (left to right): without the Rashba term, the spin bands are degenerate; with the Rashba term included, the up-spin and down-spin bands translate, making the $+k$ and $-k$ directions inequivalent; the application of a Zeeman field over a critical value $B_c$ pushes one spin-band above the Fermi level, thereby making the model effectively spinless. (c) BdG spectra $E(k)$ for $B_Z > B_c$ without (left) and with (right) the induced s-wave pairing $\Delta$, which opens a gap at the Fermi level.}
\label{fig9}
\end{figure}

A practical realization of topological superconductivity in an s-wave superconductor was proposed by Lutchyn {\it et al.} \cite{Lutchyn}, which necessitates two ingredients: (a) the Rashba spin-orbit coupling and (b) an axial Zeeman field. The Rashba nanowire is depicted in Fig.~\ref{fig9}(a) and is placed on a parent superconductor shown in green, which induces a superconducting gap inside the nanowire. Further, an in-plane, axial Zeeman field of magnitude $B_Z$ is applied.

The distinct aspect of this setup is that the Rashba spin-orbit coupling creates an asymmetry between the spins and momenta. In this case, $k \uparrow$ is not equivalent to $-k \uparrow$, which means that one cannot just take a basis of the up-spin electron and the down-spin hole, as depicted in Fig.~\ref{fig9}(b). This is primarily due to the Rashba spin-orbit coupling term that takes the form $H_{SOC}= \frac{\alpha_R}{\hbar} \left( \bm{\sigma} \times \mathbf{p} \right)\cdot \hat{z}$, where $\alpha_R$ is the Rashba coefficient, $\bm{\sigma}$ refers to the spin vector with the Pauli matrices as components, and $\mathbf{p}$ refers to the momentum. Referring to Fig.~\ref{fig9}(a), in our convention, this term simply becomes $H_R = \frac{\alpha_R}{\hbar} \sigma_y p_x$. We must thus take a full basis, that is, the up-spin electron, the up-spin hole, the down-spin electron and the down-spin hole, making the big step of graduating to what we call the 4-component Nambu spinor. Let us now describe the Hamiltonian in some detail.

First, we consider the 1-D Rashba Hamiltonian, without the superconducting pairing added \cite{cayao2017hybrid}, in the tight-binding representation in a discrete lattice \cite{Cayao,cayao2017hybrid} with $N$ sites and effective lattice constant $a$, written as
\begin{equation}\label{eq:H-TB}
    \hat{\mathcal{H}}_0=\sum_{i} c_{i}^{\dagger} \alpha_S c_{i}+\sum_{\langle i,i+1 \rangle} c_{i}^{\dagger} \beta c_{i+1}+ \sum_{\langle i,i+1 \rangle} c_{i+1}^{\dagger} \beta^{\dagger} c_{i},
\end{equation}
where $c_i= {\begin{bmatrix} d_{i \uparrow} & d_{i \downarrow} \end{bmatrix}}^{T}$ represents the annihilation operator of the spinor, with individual spin components $d_{i \sigma}$ of spin $\sigma= \uparrow, \downarrow$ on a site $i$. We then have $\hat{\mathcal{H}}_0=\sum_{i,j} c_i^{\dagger} [H_0]_{ij} c_j$, where $H_0$ is the first-quantized Rashba nanowire Hamiltonian such that
\begin{eqnarray}
\alpha_S &=& \left(\begin{array}{cc}2 t-\mu & V_Z \\ V_Z & 2 t-\mu\end{array}\right) \nonumber\\
\beta &=& \left(\begin{array}{cc}-t & t_{S O} \\ -t_{S O} & -t\end{array}\right) ,
\end{eqnarray}
where the Zeeman energy is $V_Z =g \mu_{B} B_Z/2$, with $g$ being the electronic g-factor, $\mu_B$ the Bohr magneton, and $B_Z$ the applied axial magnetic field. The tight-binding hopping parameter is $t=\frac{\hbar^2}{2m^{*}a^2}$ with $m^{*}$ being the effective mass and $\hbar$ being the reduced Planck's constant, and $t_{SO}=\frac{\alpha_R}{2a}$, where $\alpha_R$ is the Rashba coefficient. The quantity $\mu$ is the chemical potential in the nanowire, which is taken to be spatially uniform. Here $\alpha_S$ represents the on-site $2 \times 2$ matrix and $\beta$ represents the $2 \times 2 $ hopping matrix in the discretized tight-binding representation.

In the BdG representation for the superconducting state, we can write the Hamiltonian of the Rashba nanowire in its 4-component site Nambu spinor $\Psi_i= {\begin{bmatrix} d_{i \uparrow} & d_{i \downarrow} & d_{i \uparrow}^{\dagger} & d_{i \downarrow}^{\dagger} \end{bmatrix}}^{T}$ representation as $\hat{\mathcal{H}}= \frac{1}{2}\sum_{i,j} \Psi^{\dagger}_i [H_{BdG}]_{ij} \Psi_j$, where
\begin{equation} \label{eq:H-BdG}
    H_{BdG}=\left(\begin{array}{cc}H_{0} & \Delta_{m} \\
    \Delta^{\dagger}_{m} & -H_{0}^{*} \end{array}\right),
\end{equation}
with the pairing potential given as $\Delta_{m} = i \Delta ( I_N \otimes \sigma_y)$, where $\Delta$ is the superconducting order parameter induced in the nanowire by proximity effect and $\sigma_y$ is the Pauli-$y$ matrix. Increasing the magnetic field $B_Z$ (and thereby $V_Z$) in the wire drives the system into the topological phase beyond the critical Zeeman energy $V_Z^c = \sqrt{\Delta^2 + \mu^2}$, which corresponds to a critical magnetic field $B_c$ \cite{Alicea-2010,Lutchyn}.

\subsection{NEGF Equations}
As described in many earlier references, one starts with the retarded Green's function \cite{Datta_Green,camsari2020nonequilibrium} of the device region, or equivalently, the channel as
\begin{equation}
G(E) = \left [ (E+i \eta)I - H - \Sigma_L - \Sigma_R \right ]^{-1},
\label{Ret}
\end{equation}
where $H$ is the Hamiltonian matrix and $\eta$ is a small damping parameter. The lead self energy matrices $\Sigma_L$ and $\Sigma_R$ are most generally calculated from the surface Green's functions $g_{sL,sR}$ as $ \Sigma_L(E)= \beta^{\dagger} g_{sL} \beta$ and  $ \Sigma_R(E)= \beta g_{sR} \beta^{\dagger}$ with $g_{sL,sR}$ satisfying a generic recursive relation to be solved iteratively \cite{Datta_Green,Samanta} as
\begin{eqnarray}
g_{sL}(E) &=& \left [ (E+i\eta)I - \alpha_S - \beta^{\dagger} g_{sL} \beta \right ]^{-1}  \label{SG1} \\
g_{sR}(E) &=& \left [ (E+i\eta)I - \alpha_S - \beta g_{sR} \beta^{\dagger} \right ]^{-1}. \label{SG2}
\end{eqnarray}
The functions $g_{sL,sR}$ are evaluated on the plane defining the surface at the lead-channel interface, with $\alpha_S$ here being the on-site matrix on the surface plane. After recursively obtaining the surface Green's functions and evaluating the retarded Green's function \eqref{Ret}, we can proceed with the calculation of non-equilibrium quantities such as charge densities and currents. At this stage, it is worth noting that in the case of ``dispersionless contacts'', wherein one assumes a constant density of states (DOS) in the region of interest, one can bypass this step, as will be discussed shortly. However, as we will see, this step cannot be bypassed when either contact becomes superconducting.

\subsubsection{Correlator matrices}
Once we are done calculating the self energies, we need to evaluate the ``correlator'' Green's function or, equivalently, the correlator matrix \cite{Datta_Green,Jauho_book}:
\begin{equation} \label{b3}
G^{n}(E)=G(E)\left(\Sigma_{L}^{in}(E)+\Sigma_{R}^{in}(E)\right) G^{\dagger}(E).
\end{equation}
 Calculating this Green's function is equivalent to calculating the electron (hole) correlation function. Here, $\Sigma^{in}_{L,R}(E)$ represent the in-scattering functions from leads $L$ and $R$, respectively, which can be evaluated using
\begin{equation} \label{b4}
\begin{aligned}
\Sigma_{\alpha}^{in}(E) =i\left[\Sigma_{\alpha}(E)-\Sigma_{\alpha}^{\dagger}(E)\right] f_{\alpha}(E)
=\Gamma_{\alpha}(E) f_{\alpha}(E),
\end{aligned}
\end{equation}
where $f_{\alpha}= f(E-\mu_{\alpha})$ represents the Fermi-Dirac distribution in either lead $\alpha= L(R)$ with chemical potential $\mu_{\alpha}$. The term $\Gamma_{\alpha}(E)$ is called the broadening matrix, which is set by the anti-Hermitian part of the self energy matrix. We wish to quickly connect the above notation to the standard NEGF parlance \cite{Jauho_book}, in which one uses the retarded and advanced nomenclature for the Green's functions and self energies, that is, $G^{r(a)}$ and $\Sigma^{r(a)}$ for $G^{(\dagger)}$ and $\Sigma^{(\dagger)}$. The correlator is related to the ``lesser'' Green's function as $G^{n}= -i G^{<}$ and the in-scattering functions are related to the lesser self energies as $\Sigma^{in}=-i \Sigma^{<}$.

\subsubsection{Current operator}

In this formulation, transport properties are calculated from the elements of the current operator matrix. A rigorous but straightforward calculation based on fundamental considerations gives the current operator matrix
\begin{equation} \label{b5}
\begin{aligned}
I_{L}^{o p}(E)= \frac{ie}{h}\left[G(E) \Sigma_{L}^{in}-\Sigma_{L}^{in} G^{\dagger}(E)\right.
\left.+G^{n}(E) \Sigma_{L}^{\dagger}(E)-\Sigma_{L}(E) G^{n}(E)\right].
\end{aligned}
\end{equation}
This current operator typically signifies electron currents and, as explained in standard NEGF references \cite{Datta_Green}, taking its trace can bring one back to the well-known current formula, which reads
\begin{equation} \label{b6a}
\begin{aligned}
I_{L}(E)= \frac{e}{h}\mathbf{Tr}\left[\Sigma^{in}_{L}(E) A(E) - \Gamma_{L}(E) G^{n}(E)\right],
\end{aligned}
\end{equation}
where $A(E) = i\left[G(E)-G^{\dagger}(E)\right]$ is the spectral function. From the above equation, it is straightforward to derive the Landauer transmission formula \cite{Datta_Green} for the currents.

However, the above current operator must be suitably modified in Nambu space and all quantities must be consistent with the BdG Hamiltonian. The net current through contact $\alpha$ is the difference between electron and hole currents in Nambu space. We now update the current operator in \eqref{b5} to evaluate the currents from first principles as
\begin{equation} \label{b10}
I_{L}^{o p}(E)=\frac{ie}{h} \tau_{z}\left[G(E) \Sigma_{L}^{in}(E)-\Sigma_{L}^{in}(E) G^{\dagger}(E)+G^{n}(E) \Sigma_{L}^{\dagger}(E)-\Sigma_{L}(E) G^{n}(E)\right],
\end{equation}
where $\tau_z = \sigma_z \otimes I_{N \times N}$, with $\sigma_z$ being the Pauli-$z$ matrix and $I_{N \times N}$ the identity matrix of dimension $N\times N$. The next step is to take the trace of the above equation, which in general need not reduce to the form of \eqref{b6a}. Specifically, when the contacts are superconducting, the non-diagonal structure of $\Sigma_{L(R)}$ implies that using \eqref{b6a} may lead to erroneous results, particularly when evaluating Josephson currents.
The above current operator leads to the net current becoming
\begin{equation} \label{b11}
I_{\alpha}=\int dE \left[ I_{\alpha}^{(e)}(E) -I_{\alpha}^{(h)}(E) \right],
\end{equation}
where each current $I^{(e),(h)}_{\alpha}$ can be evaluated separately using the form in \eqref{b5} or \eqref{b6a}.
It is then instructive in our context to note that the various matrices defined within the approach will have a matrix structure due to the electron-hole Nambu space.

\section{Voltage-driven transport}
\label{sec:voltage}

\begin{figure}[h!]
\centering
\includegraphics[width=4in]{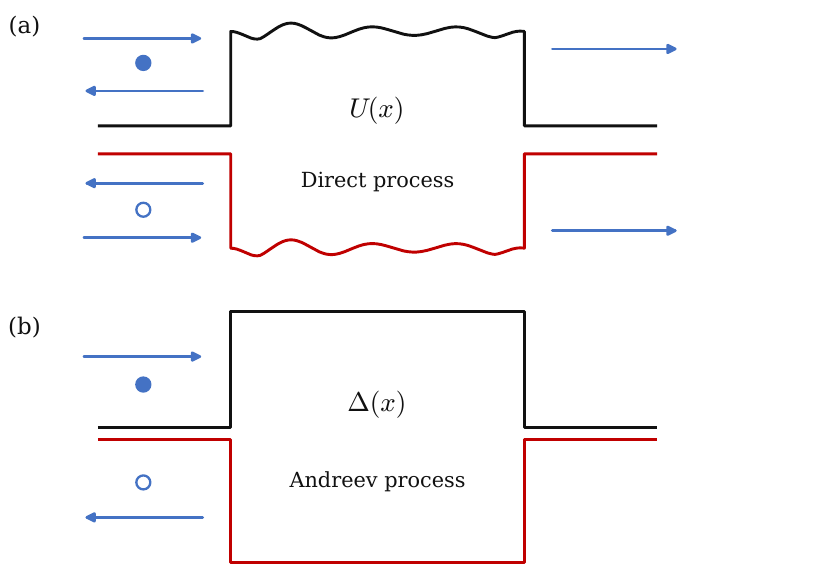}
\caption{Andreev reflection, a fundamental transport process in superconducting hybrids where the electron reflects as a hole. (a) The familiar reflection across a barrier with an electrostatic potential $U(x)$. In the BdG picture, one has to combine this with the hole barrier, which acts independently. (b) When a superconducting pair potential is introduced, this acts as an ``off-diagonal'' potential, which couples the electrons and holes, thereby resulting in an electron reflecting as a hole, and vice versa (not shown).}
\label{fig4}
\end{figure}

 As a prelude to understanding the transport across superconducting hybrid devices, it is of prime importance to have a physical intuition and feel for the Andreev processes shown in Fig.~\ref{fig4}. This will form the basis of all discussions to follow. Andreev reflections arise naturally from the BdG Hamiltonian, which has the form
 \begin{equation}
 H_{BdG}= \begin{pmatrix}
(H_{\uparrow} + U - \mu) & \Delta \\
\Delta^{*} & - (H_{\downarrow}+U - \mu)
\end{pmatrix},
\label{BdG_2}
\end{equation}
where $H_{\uparrow (\downarrow)}$ refers to the Hamiltonian of the up (down)-spin sector before performing our BdG trick, and $U$ refers to the local potentials that give rise to various reflections and transmission processes, a classic example of which is the tunneling problem. The $\Delta$ part can also be viewed as a potential, but one that couples the up-spin (upper) block with the down-spin (lower) block.

 We notice that there are two ``potentials'', the $U$ and the $\Delta$. The former can be treated as the diagonal potential that results in normal reflection processes, the ones that we are typically used to and that give rise to standard quantum mechanical reflection phenomena. The latter, the ``off-diagonal'' potential, is the one we must now get used to, which comes from the pairing potential. At the mathematical level, it is straightforward to see from \eqref{BdG_2} that this potential is responsible for the coupling between the electron and the hole sectors. This is called the Andreev reflection, in which the incident electron is reflected as a hole. Now, we can see that in superconducting hybrid systems, one is faced with both normal reflections, wherein electrons and holes reflect independently, and Andreev reflections, in which electrons reflect as holes! We will now see that these processes play an important role in all the devices to be discussed.

\subsection{N-S interface}
As a first example, let us work on a first consequence of the Andreev process \cite{BTK}, which is the well-known conductance doubling phenomenon.
In the ballistic regime, one is quite familiar with the conductance quantization, in which each mode conducts with a conductance $G=\frac{2e^2}{h}$. This is a straightforward and well-known aspect of electronic conduction via a ballistic channel \cite{Datta_Green}, or a ballistic mode, between the left and the right lead. We will now see the conductance doubling that happens in the case of the N-S interface.

To get a feel for the conductance doubling, one has to get a feel for what is known as a ``sub-gap'' process. Just like a regular barrier potential as shown in Fig.~\ref{fig4}(a) in device structures can be thought of as a gap for the transmission of electrons, or holes equivalently, the gap parameter $\Delta$, as we see from Fig.~\ref{fig4}(b), induces a gap inside a superconducting region. However, this is not a forbidden energy gap but rather a superconducting gap, implying that the energy range $-\Delta < E < \Delta$ is reserved for the Andreev processes!

Such processes can be probed via what we commonly term transport spectroscopy. While the term ``spectroscopy'' may remind the reader of optical methods, one must note that the application of a voltage bias also probes energy levels of the system. This can be done by plotting the conductance-voltage (G-V) characteristics, wherein $G= \frac{\partial I }{\partial V}$ at every bias point. This brings to the fore the nature of the energy spectrum inside the channel with the applied voltage taking the role of the energy axis. We will now quickly show that such transport spectroscopy, when performed on an N-S interface, will reveal a sub-gap conductance of $\frac{4e^2}{h}$, when the applied voltage lies in this region, that is, $-\Delta < eV < \Delta$.

\begin{figure}
\centering
\includegraphics[width=5.5in]{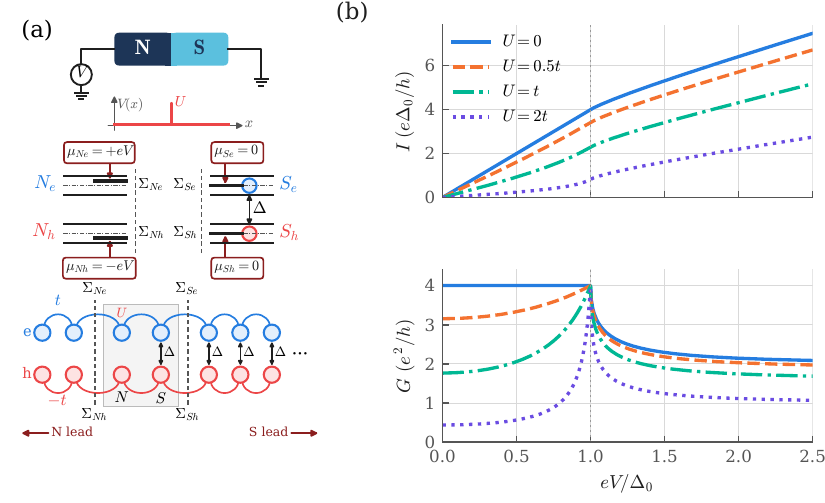}
\caption{The N-S interface: conductance doubling and the effect of lowering the transparency. (a) (top panel) Typical N-S structure schematic, with a barrier $U$ introduced in the middle for the purpose of lowering the transparency due to imperfect interfaces. (middle panel) Depiction of the contacts, and (bottom panel) lattice model for the transport calculation in electron-hole Nambu space, with a device region of one N site (carrying the barrier $U$) and one S site. (b) Current-voltage (I-V, top) and conductance-voltage (G-V, bottom) characteristics computed with the BdG-NEGF formalism for $\Delta_0 = 0.02t$ at half filling and $T \rightarrow 0$. We see a clear conductance doubling for $eV/\Delta_0 < 1$ and an asymptotic approach to the conductance quantum $2e^2/h$ at higher voltages due to quasiparticle transport. We also note the degradation of the sub-gap conductance with increasing barrier potential $U$.}
\label{fig5}
\end{figure}

The derivation of the conductance doubling phenomenon can be done via scattering theory \cite{BTK}. However, let us obtain this using the NEGF current operator derived in \eqref{b10} and \eqref{b11}, simply noting the block structures \eqref{Block} of the matrices involved. Let us have a closer look at Fig.~\ref{fig5}, in which the left panel describes a schematic of the structure. Since we work in the electron-hole Nambu space, each contact has two components, the electron and the hole, labeled in the middle panel as $N_e$ and $N_h$ on the N-side and $S_e$ and $S_h$ on the S-side. This gives rise to a few subtleties with respect to the evaluation of the in-scattering functions when a bias voltage is impressed on either contact. In this case, we will assume that the voltage is impressed on the N-side. The energetics of electrons and holes necessitates us to note that upon impressing a voltage $V$, the electronic chemical potential translates to $\mu_{Ne} = +eV$ and the hole chemical potential translates to $\mu_{Nh} = -eV$. It is like each contact splits into two viable contacts, the electron and the hole contact, respectively! All this is simply due to the BdG framework!

Let us first reiterate the block matrix structure of the contact broadening matrices. For the normal contact, which is diagonal in Nambu space, we can write $\Gamma_{N}=\Gamma^{ee}_{N}+\Gamma^{hh}_{N}$, where the superscripts $ee(hh)$ represent the electron (hole) diagonal part of the self energy or broadening matrix. We then note that the in-scattering functions for the electron and hole sub-blocks of the N-contact are given as $\Sigma^{in,ee}_{N} = \Gamma_{N}^{ee} f(E- \mu_{N})$ and $\Sigma^{in,hh}_{N} = \Gamma_{N}^{hh} f(E + \mu_{N})$. The superconducting contact, on the other hand, has a broadening matrix $\Gamma_S$ with off-diagonal elements in Nambu space, and since it is grounded, $\mu_S=0$, its in-scattering function is simply $\Sigma^{in}_{S} = \Gamma_{S} f(E)$. With these substitutions, one can now use the matrix structure to derive the current across the N-S junction using the electron or hole current operator at the N-contact as
\begin{equation} \label{NS_Andreev}
\begin{aligned}
I_{N}^{e(h)}(E) &=\frac{e}{h}\left( \underbrace{\mathbf{Tr}\left(\Gamma_{N}^{e e(h h)} G \Gamma_{S} G^{\dagger}\right)}_{T_{D}}\left[f_{N}^{e e(h h)}(E)-f(E)\right]\right) \longrightarrow (i)\\
&+\frac{e}{h}\left(\underbrace{\mathbf{Tr}\left(\Gamma_{N}^{e e(h h)} G \Gamma_{N}^{h h(e e)} G^{\dagger}\right)}_{T_{A}}\left[f_{N}^{e e(h h)}(E)-f_{N}^{h h(e e)}(E)\right]\right) \longrightarrow (ii),
\end{aligned}
\end{equation}
where term (i) represents the direct transmission process of either the electron or the hole, term (ii) represents the direct Andreev transmission, and $f^{ee}_{N} = f(E-\mu_{N})$, $f^{hh}_{N} = f(E+\mu_{N})$. Note that term (ii) above involves only the N-contact, since the Andreev process happens locally at the N-contact. Since this contact actually breaks into two contacts, the difference in the Fermi-Dirac distributions becomes $[f(E-\mu_N) - f(E + \mu_N)]$.

Now, based on \eqref{b11} and the fact that electron and hole currents add up, we can see that the total current is double that of each sector that is defined in \eqref{NS_Andreev}.  We hence have the current at the N-side as
\begin{equation}
I_N = \frac{2e}{h} \int dE \left( T_D(E) [f(E - eV) -f(E)] + T_A(E) [f(E-eV) - f(E+eV) ] \right).
\end{equation}
From the above, we can analytically calculate the conductance by setting the temperature $T \rightarrow 0$, and taking derivatives with respect to the applied bias at the N-side. For $-\Delta < eV < \Delta$, only the Andreev transmission occurs, with a probability of unity, since the superconducting segment is infinitely long. From this, we get $I_N(V) = \frac{4e^2}{h}V$, and hence $G_N(V)= \frac{4e^2}{h}$, representing the conductance doubling in the sub-gap regime. In the supra-gap regime, $eV \gtrsim \Delta$, the direct transmission process also occurs such that $T_A <1$ and $T_D <1$, which gives a conductance $G_N(V)= \frac{4e^2}{h} T_A + \frac{2e^2}{h} T_D$, with a suppression of $T_A$ with increasing bias. In the asymptotic limit of large energies, only the direct transmission dominates, due to quasiparticle transmission, and this leads to a conductance of $\frac{2e^2}{h}$ at large bias.

One can now set up the NEGF to numerically verify this. In the computational framework, we take the device region to be one N-atom and one S-atom, with the left (right) contact being normal (superconducting). The lattice setup is shown in the lower part of Fig.~\ref{fig5}(a). The lattice Hamiltonian for the two-site system is a $4 \times 4$ matrix with the appropriate $\alpha$ and $\beta$ matrices. For the normal site, $\Delta =0$, and for the superconducting site, we choose an appropriate $\Delta$. The self energies at both ends are calculated via the surface Green's function algorithm, following which the current operator is used to evaluate the currents, whose numerical derivative gives the conductance. In the numerical case, we also introduce a potential $U$ of varying magnitude to simulate imperfect interfaces, which relates to the ``transparency'' of the interface. The results shown in Fig.~\ref{fig5}(b) replicate the well-known Blonder-Tinkham-Klapwijk (BTK) results \cite{BTK}. We specifically note that when $U=0$, we clearly see the conductance doubling of $\frac{4e^2}{h}$ in the sub-gap region $-\Delta < eV < \Delta$, and the conductance reaching the asymptotic value of $\frac{2e^2}{h}$ in the supra-gap region due to direct transmission processes. As $U$ increases, we notice a suppression of the sub-gap Andreev processes with an increased dominance of the normal reflection processes, as clearly seen from the lower panel of Fig.~\ref{fig5}(b). This example clearly elucidates the competition between the direct and Andreev processes due to the presence of both the diagonal and the off-diagonal components of the potential within the BdG framework.
\subsection{N-S-N structure}
We now move to the NSN setup, wherein we have two N-S interfaces with the superconductor as the device region, and the two N-regions as contacts. We now label the contacts $\alpha =L/R$, and note a few important aspects. Due to the presence of two interfaces, one can imagine a situation akin to a double barrier device in which multiple reflection processes give rise to allowed resonances for transmission. In a similar fashion, we have multiple Andreev reflections that give rise to similar resonances termed Andreev bound states (ABS) \cite{cayao2017hybrid}. Understanding transport across the NSN system is what is known as ABS spectroscopy. We will now elaborate on the transport calculation before proceeding to some important cases of ABS spectroscopy.

\begin{figure}
\centering
\includegraphics[width=5.5in]{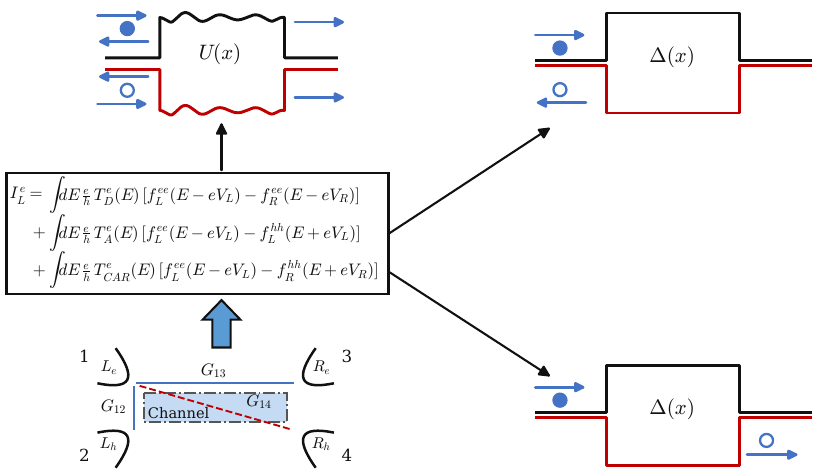}
\caption{The NSN system. Three transport processes are now involved: (i) the direct transmission, (ii) the Andreev reflection, which we now term the local Andreev process, and (iii) the crossed Andreev reflection. The NEGF current operator derived in the text translates consistently with the Landauer-B\"uttiker-style formula, which can be thought of as the four-terminal transport process depicted at the bottom of the left panel.}
\label{fig6}
\end{figure}

Due to the two N-S interfaces, a bias can be applied across the device, with a generic bias condition on $\mu_L$ and $\mu_R$. Furthermore, with each contact split into electron and hole sections, the analysis will now be based on an elaborate four-terminal Landauer-B\"uttiker setup as shown in Fig.~\ref{fig6}. We will now have an additional Andreev process called the crossed Andreev reflection (CAR), which corresponds to the transmission of electrons to holes across the device, i.e., an electron from the left (right) contact is transmitted as a hole at the right (left) contact. We can now derive the complete formula for the currents from the current operator. Following the general diagonal structure of the self energy matrices of normal contacts in Nambu space such that $\Gamma_{\alpha}=\Gamma^{ee}_{\alpha}+\Gamma^{hh}_{\alpha}$, where the superscripts $ee(hh)$ represent the electron (hole) diagonal part of the self energy or broadening matrix, we can derive the current across the system as a sum of three components \cite{Duse_2021,leumer2020linear},
\begin{equation} \label{NSN_Andreev}
\begin{aligned}
I_{L}^{e(h)}(E) &=\frac{e}{h}\left( \underbrace{\mathbf{Tr}\left(\Gamma_{L}^{e e(h h)} G \Gamma_{R}^{e e(h h)} G^{\dagger}\right)}_{T_{D}}\left[f_{L}^{e e(h h)}(E)-f_{R}^{e e(h h)}(E)\right]\right) \longrightarrow (i)\\
&+\frac{e}{h}\left(\underbrace{\mathbf{Tr}\left(\Gamma_{L}^{e e(h h)} G \Gamma_{L}^{h h(e e)} G^{\dagger}\right)}_{T_{A}}\left[f_{L}^{e e(h h)}(E)-f_{L}^{h h(e e)}(E)\right]\right) \longrightarrow (ii)\\
&+\frac{e}{h}\left(\underbrace{\mathbf{Tr}\left(\Gamma_{L}^{e e(h h)} G \Gamma_{R}^{h h(e e)} G^{\dagger}\right)}_{T_{CAR}}\left[f_{L}^{e e(h h)}(E)-f_{R}^{h h(e e)}(E)\right]\right) \longrightarrow (iii),
\end{aligned}
\end{equation}
where, in addition to the expression in \eqref{NS_Andreev}, we have term (iii), which represents the CAR process.

In order to set up the transport simulations, both contacts are normal, and one can potentially bypass the surface Green's function calculations. We make what is called the wide-band approximation, such that a constant density of states \cite{cayao2017hybrid,Duse_2021} is assumed in the energy range of interest. This results in a constant $\gamma$ value for each relevant element of the broadening matrix $\Gamma$. The structure of this broadening matrix can hence be written as $\Gamma^{ee}_L = \Gamma_L(1,1)=\gamma$, $\Gamma^{hh}_L = \Gamma_L(2,2)=\gamma$, $\Gamma^{ee}_R = \Gamma_R(2N-1,2N-1)=\gamma$, $\Gamma^{hh}_R = \Gamma_R(2N,2N)=\gamma$ and zeros otherwise. The Andreev transmission can then be written as $T_A(E) = \gamma^2 | G^{eh}_{11}(E) |^2$ and the crossed Andreev transmission as $T_{CAR}(E) = \gamma^2 | G^{eh}_{1N}(E) |^2$, and the direct transmission as $T_D(E) = \gamma^2 | G^{ee}_{1N}(E) |^2$. Here, $G^{ee(hh)}_{ij}$ represents the $(i,j)$ element of the electron (hole) diagonal block of the retarded Green's function in Nambu space and $G^{eh(he)}_{ij}$ represents that of the off-diagonal block of the retarded Green's function in Nambu space.

Having discussed the basics of transport modeling, we now wish to elaborate on current topics of interest. As one can note, the formulation is general, and what will differ are the working details, which will ultimately depend on the Hamiltonian of the device region. As a timely and important example, we will cover the topic of topological superconductivity from the perspective of quantum transport within the mold of transport spectroscopy. We will steer clear of the details of topological physics \cite{Hasan,Zhang,Nayak}, which is discussed at the level of equilibrium physics, and rather focus on the practical aspects of setting up transport calculations. We will focus on an interesting manifestation of the ABS, which occurs at zero energy, called the Majorana bound state (MBS) or the Majorana zero mode (MZM).
\subsection{Majorana modes in the Kitaev model}

\begin{figure}[b!]
\centering
\includegraphics[width=5.5in]{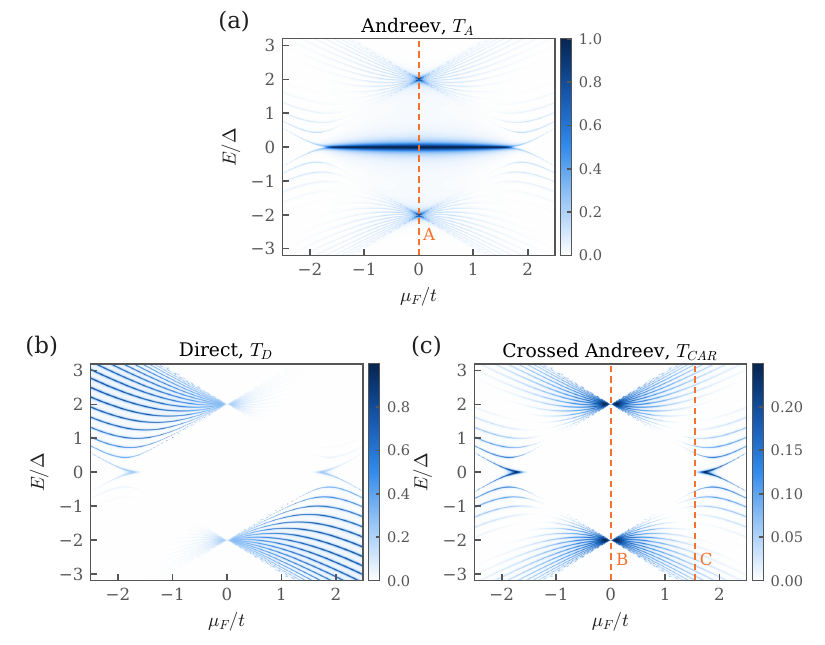}
\caption{Contributions corresponding to the various transport processes: (a) Andreev transmission spectrum indicating that the Majorana conductance quantization is exactly at zero bias, robust, and entirely a local Andreev process at the same contact, (b) direct transmission spectrum for the electron sector only, which is asymmetric in energy since particle-hole symmetry is restored only upon adding the hole-sector contribution, and (c) crossed Andreev transmission spectrum, calculated for a chain of $N=20$ sites with $\Delta = t$ and $\Gamma = 0.2t$. The cuts A, B and C in (a) and (c) represent the conditions $\mu_F/t=0$, $0.01$ and $1.55$, respectively.}
\label{fig8}
\end{figure}
The understanding of the topological modes that the Kitaev chain supports has been dealt with in many references \cite{Hasan,Zhang}, and our purpose here is not to repeat this aspect. We will instead focus on the conductance calculations and how to detect the topological regimes. For this, it will suffice to now know that the topological regime occurs for $\Delta \neq 0$ and $|2t/\Delta| > |\mu_F/\Delta|$, and in this regime a special kind of ABS, the MBS introduced above, occurs at zero energy. These states are supposed to show a precise quantization of the Andreev process \cite{Alicea-2010,Leijnse-2012}, as will be calculated using the NEGF formalism.
In order to simulate the transport, as usual, we work with the channel Green's function by incorporating the leads via self energies,
\begin{equation}
G(E) = \left [ (E+i \eta)I - H_{KC}^{BdG} - \Sigma_L - \Sigma_R \right ]^{-1},
\label{Ret_KC}
\end{equation}
and follow the same framework as described in the previous section. As a precursor to understanding transport spectroscopy, we plot the corresponding contributions of the various transport processes. We set $\Gamma =0.2t$ and $\Delta = t$, and depict the different contributions to the transmission as a function of $\mu_F$. Although topological modes have a characteristic equilibrium property, in this case the winding number \cite{Leumer_2020}, we elucidate the transport physics \cite{leumer2020linear} as one enters the topological regime, i.e., $|2t/ \Delta| > |\mu_F/\Delta|$, for a non-zero $\Delta$. One can clearly note that the Andreev transmission spectrum in Fig.~\ref{fig8}(a) retains a value of unity at zero energy within the topological region, indicating that the Majorana conductance quantization at zero bias is robust and purely an Andreev resonant process. We also plot the direct transmission spectrum in Fig.~\ref{fig8}(b), which is computed for the electron sector alone, $T_D^{(e)}(E)$. This is why the spectrum in Fig.~\ref{fig8}(b) appears asymmetric about $E=0$. Particle-hole symmetry of the BdG Hamiltonian relates the hole-sector transmission to the electron-sector one via $T_D^{(h)}(E)=T_D^{(e)}(-E)$, so that the symmetry is restored only when the contributions of the electron and the hole sectors are summed. We also show the crossed Andreev transmission spectrum in Fig.~\ref{fig8}(c), clearly showing that their zero-bias contribution is absent in the topological regime. This is the topological transport signature that is supposed to be a diagnostic tool for the occurrence of Majorana bound states! We now understand transport spectroscopy in detail taking the physical realization into account.
\subsection{Majorana modes in the Rashba nanowire}

\begin{figure}[b!]
\centering
\includegraphics[width=5.5in]{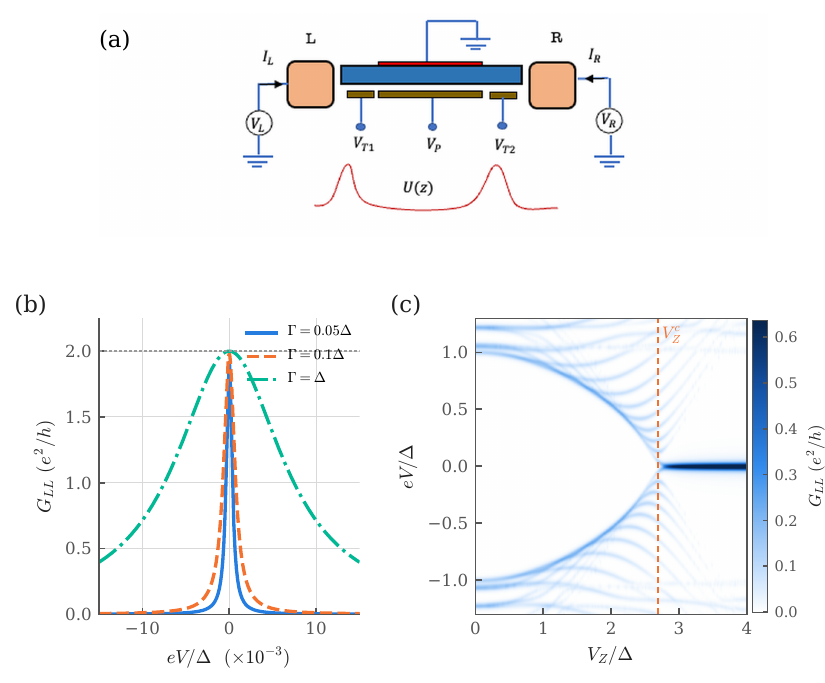}
\caption{The Rashba nanowire: (a) Schematic of a typical transport experiment in which the conductance spectroscopy is performed. A section of the Rashba nanowire is placed beneath a grounded superconductor such that superconductivity is induced in the wire. A set of gates modulate the potentials, and specifically $V_{T1(T2)}$ adjust the tunnel coupling to the leads. (b) The Majorana conductance quantization as reflected by the local conductance $G_{LL}(V)$ at $V_Z = 1.2\,V_Z^c$ for three values of the tunnel coupling $\Gamma$. Although the signal broadens, the peak is maintained and quantized at $\frac{2e^2}{h}$. (c) The local conductance spectrum $G_{LL}(V,V_Z)$ as a function of applied bias (vertical axis) and axial Zeeman energy (horizontal axis), for $\Gamma = \Delta$ at $k_B T = 0.01\Delta$ (thermal broadening lowers the zero-bias peak below $2e^2/h$). Parameters: $m^*=0.015m_0$, $\alpha_R = 0.8$~eV\AA, $\Delta = 0.25$~meV, $\mu = 2.5\Delta$, wire length $4~\mu$m, lattice constant $a=15$~nm. The peaks coalesce into the zero bias peak at the critical Zeeman energy $V_Z^c$, whose position is shown by the vertical dashed line. In the ideal case, this marks the topological transition and the setup must support Majorana bound states.}
\label{fig10}
\end{figure}

The typical transport spectroscopy setup that is used to probe Majorana modes in the Rashba nanowire is schematized in Fig.~\ref{fig10}(a). This setup has three gates: a plunger gate $V_P$ and two tunnel gates, $V_{T1}$ and $V_{T2}$, on the two sides. The plunger gate controls the overall chemical potential $\mu$ of the setup and the tunnel gates modulate the coupling to the two normal contacts $L$ and $R$. A sample of the electrostatic potential profile is schematized in the lower part of Fig.~\ref{fig10}(a). The voltages $V_L$ and $V_R$ can be applied at either terminal and the currents $I_L$ and $I_R$ can be measured separately. With this setup, it is possible to define a conductance matrix \cite{puglia,Puglia_Cond_Matrix} that accommodates both the local and the non-local measurements \cite{Yeyati_SCF,Duse_2021,leumer2020linear,Kejriwal,Akhmerov},
\begin{equation}
\mathrm{G}=\left(\begin{array}{cc}
G_{L L} & G_{L R} \\
G_{R L} & G_{R R}
\end{array}\right)=\left(\begin{array}{cc}
\left.\frac{\partial I_{L}}{\partial V_{L}}\right|_{V_{R}=0} & \left.\frac{\partial I_{L}}{\partial V_{R}}\right|_{V_{L}=0} \\
\left.\frac{\partial I_{R}}{\partial V_{L}}\right|_{V_{R}=0} & \left.\frac{\partial I_{R}}{\partial V_{R}}\right|_{V_{L}=0}
\end{array}\right).
\end{equation}
Rewriting the terminal current for, say, the electron sector, we find
\begin{equation} \label{2}
\begin{aligned}
I_{L}^{(e)}=&\frac{e}{h} \left\{\int d E\, T_{A}^{(e)}(E)\left[f\left(E-e V_{L}\right)-f\left(E+e V_{L}\right)\right]\right.\\
&+\int d E\, T_{CAR}^{(e)}(E)\left[f\left(E-e V_{L}\right)-f\left(E+e V_{R}\right)\right] \\
&\left.+\int d E\, T_{D}^{(e)}(E)\left[f\left(E-e V_{L}\right)-f\left(E-e V_{R}\right)\right]\right\},
\end{aligned}
\end{equation}
where $T^{(e)}_{D}(E)$, $T^{(e)}_{A}(E)$, and $T^{(e)}_{CAR}(E)$ represent the energy-resolved transmission probabilities for the direct, Andreev and crossed-Andreev processes involving the left and right contacts for the electronic sector of the Nambu space.

Further evaluation of the local conductance at $T \rightarrow 0$ yields
\begin{equation} \label{4}
\begin{aligned}
\left.G_{LL}(V)\right|_{T \rightarrow 0} \equiv \frac{e^2}{h}\left[T_{A}(E=e V)+T_{A}(E=-e V)\right.\\
\left.+T_{CAR}(E=eV)+T_{D}(E=e V)\right],
\end{aligned}
\end{equation}
which can be evaluated as described in recent works \cite{Akhmerov,Kejriwal}. The direct transmission term typically accounts for the quasiparticle flow at energies beyond the gap of the parent superconductor and will be of minimal consequence to our analysis, which only concerns sub-gap transport \cite{Akhmerov}.
The non-local conductance is given by
\begin{equation} \label{eq5}
\begin{aligned}
\left.G_{LR}(V)\right|_{T \rightarrow 0} \equiv \frac{e^2}{h}\left[T_{CAR}(E=-e V)-T_{D}(E=e V)\right],
\end{aligned}
\end{equation}
from which, we note that the non-local conductance can be negative \cite{Akhmerov}. This is an important aspect of the topological gap protocol, which was devised as a further diagnostic for MBS detection. Before we discuss this, let us point out a few interesting nuances related to the Majorana conductance spectroscopy.

Let us first discuss the local conductance $G_{LL}(V)$ as plotted in Fig.~\ref{fig10}(b). We have plotted this for three different values of contact couplings. It is well known from standard device physics in the ballistic regime that the conductance quantum is only a maximum value for a given ballistic channel. Contact-induced broadening typically diminishes the maximum conductance \cite{datta2005quantum}. However, the present effect, whether having a topological origin or simply being a single-mode Andreev reflection at zero energy, shows a precise peak with a quantized value that is unhindered by broadening, although the $G(V)$ signal broadens significantly with an increase in $\Gamma$. This feature was one of the earliest diagnostics for MBSs. The tunnel coupling to the wire, or equivalently the broadening, was reduced via the potential $U(z)$ induced by the gates $V_{T1(T2)}$, with the expectation of maintaining the zero-bias conductance signature.

This early diagnostic, which is based on the zero-bias conductance peak, can be further visualized in Fig.~\ref{fig10}(c), wherein the onset of the topological regime is marked by the ``coalescing'' of the conductance peaks \cite{Andreev_Majorana,Mourik-2012} into one that occurs at zero bias via the application of a magnetic field, represented here by $V_Z$ along the horizontal axis of the plot. However, this diagnostic soon proved to be prone to false positives, with impurity states being able to mimic such an effect. This led to the topological gap protocol \cite{TGP_1,TGP_2}, which combines the local and the non-local conductance traces into a more stringent experimental test for the presence of MBSs. The reliability of this protocol, however, continues to be debated \cite{Legg_TGP,MQ_response}.

The simulation of this protocol is quite involved, but can be done in principle \cite{Arora_2024}. Here, we will only give a short account. We hope that an advanced reader can use the basic simulation cues from this work to set up a detailed platform to understand and assimilate this aspect. The non-local conductance spectra can be simulated using \eqref{eq5}. We note that the expression for the non-local conductance indeed has a relative negative sign between the direct and the CAR components. Most importantly, it does not have the local Andreev component, implying that at zero bias, in the presence of a true MBS, the non-local conductance vanishes. This also implies that the non-local conductance changes its sign at this crossing point. The gap in the local conductance spectrum typically closes when the zero energy modes form, either due to the presence of localized impurities or due to the actual topological transition. The zero-bias conductance line then appears through the extent of the topological phase. The non-local conductance, on the other hand, must show a gap closing and reopening. As always, however, there may be other effects near zero bias for finite lengths due to the parity crossings as discussed in recent theoretical works \cite{Kejriwal} that can yield false positives. In the current scenario, there are newer explorations that aim to modify the transport spectroscopy setup to involve quantum dots \cite{Leo_QD,PRXQuantum.5.010323} coupled with superconductors. These ideas could not only give better spectroscopy probes, but could also open up newer avenues such as simulating minimal Kitaev chain behavior. Only time will tell when and how future explorations will lead to an eventual breakthrough.
\section{Phase-driven transport: Josephson effects}
\label{sec:josephson}
Thus far, we have only dealt with a voltage bias. Referring back to Fig.~\ref{fig2}, we notice that one can also apply a phase-bias in superconducting hybrid setups. This can be done in the SNS configuration, which also comprises two N-S junctions but with the two superconductors as contacts. The Josephson effect is of great technological relevance due to being a viable and scalable qubit technology. It can also be used as a separate diagnostic for MBS states and for ABS spectroscopy \cite{Praveen} in general. Applications apart, the Josephson effect provides very interesting and subtle physics that we will now discuss.
\begin{figure}[b!]
\centering
\includegraphics[width=5.5in]{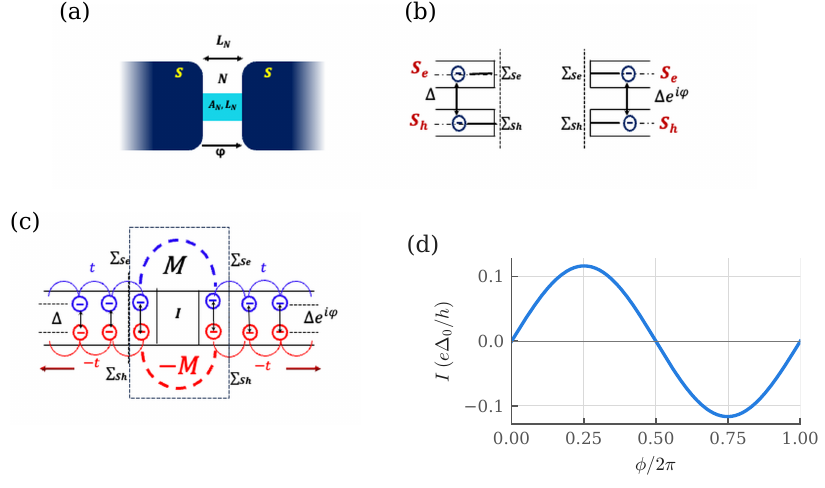}
\caption{The SIS system and the Josephson effect. (a) The classic Josephson effect is observed when the normal region in the sandwich is replaced by a very thin insulating region. (b) Typical contact topographies used for the calculation, wherein the phase gradient is induced via the pairing potentials. (c) NEGF calculation using the transfer approach. Here, one atom from each of the left and right contacts is taken as the ``channel'' with a weak coupling $M$ across them. (d) The well-known sinusoidal current-phase relationship simulated from the structure shown in (c) with $M=0.1t$ and $\Delta_0=0.02t$; its amplitude agrees with the Ambegaokar-Baratoff value $\pi T_N e\Delta_0/h$ \cite{Ambegaokar_Baratoff} to within a few percent, where $T_N$ is the normal-state transmission of the junction.}
\label{fig11}
\end{figure}

\subsection{S-I-S structures}
That a current can be driven between two superconductors by simply applying a phase gradient is quite an astounding concept at first. We must first understand what we mean by the phase gradient. One must recall that the pairing term is in general a complex number and can be written as $\Delta = |\Delta| e^{i\phi}$, and if the two superconductors have different phase terms, a current can be induced between them by simply having a tunnel barrier separating them. We call this setup the SIS system, in which the ``I'' stands for the insulator, creating the tunnel barrier. The actual setup is schematized in Fig.~\ref{fig2}(b), in which a magnetic flux around a loop is used to create this phase difference between the two ends of the superconductor, with a small insulating barrier in between.

The phase term is a bit non-intuitive to understand, but one way to think of it is in terms of the Fock space picture \cite{Prange}, where the phase term connects two spaces differing by two particle numbers. This is because the superconducting pairing energy connects an $N$-particle state with the $(N \pm 2)$-particle spaces. One can then construct a tight-binding-like model that connects the energies, such that the energy-phase dispersion relationship, as in the tight-binding case, is $E(\phi) = -2E_J \cos \phi$. Here, the phase takes the role of the crystal momentum in the regular tight-binding model, and the electron number is the conjugate variable. A derivative of the above dispersion relationship gives the Josephson current, whose sinusoidal dependence on the phase is termed the current-phase relationship (CPR). This is also termed the dc Josephson effect, in which a current flows purely due to a phase gradient at zero voltage bias conditions. When a bias is applied, one has both quasiparticle transport as well as currents that depend on bias and what is called the Josephson frequency, giving rise to the ac Josephson effect. Both the dc and the ac Josephson effects can also be spectroscopic tools that can even be used to point to the existence of MBSs. In this tutorial, we will not cover the ac Josephson effect, which involves going beyond dc transport within the NEGF formalism.

Let us now simulate the dc Josephson effect using the NEGF formalism. We begin with the SIS system, in which the insulator acts as a ``weak link'' between the superconductors, as depicted in Fig.~\ref{fig11}(a) and (b). First of all, we now have two superconducting contacts, and hence we have to solve for the self energies in a proper fashion, i.e., use the surface Green's function method. Since this is a weak link, we perform a simple trick that makes the calculation a bit more transparent \cite{Samanta}. The device region consists of two points, one from each contact, coupled with a weak tunneling matrix term $M$, which is much smaller than the pairing energy or the hopping terms, as schematized in Fig.~\ref{fig11}(c).

We are used to evaluating the currents at a contact, more precisely, the current between the last (first) contact point and the first (last) device point. In the dc case, due to current conservation, one can also calculate the current inside the device region, more specifically, between any two adjacent points on the lattice. In this formulation, the currents can be deduced from the correlation function as
\begin{equation}
I_{i,i \pm 1}(E)= \frac{ie}{h} \mathbf{Tr} \left( \tau_z \left [ H_{i,i \pm 1} G^{n}(i \pm 1, i) - G^{n}(i,i \pm 1)H_{i \pm 1,i} \right ] \right ),
\label{Iop}
\end{equation}
where the $H_{i,i \pm 1}$ term represents the hopping part of the Hamiltonian in BdG space and the relevant off-diagonal parts of the correlation function are included. In this case, we have the $M$ matrix that acts as this hopping term. Using this, one can easily write the current operator for the SIS case. Note that our Hamiltonian is a $4 \times 4$ matrix in Nambu space. With the indices labeling the blocks with respect to the site index, the diagonal parts are $H_{1,1} = \begin{pmatrix} (\epsilon - \mu) & \Delta e^{i \phi_1} \\ \Delta e^{-i \phi_1} & -(\epsilon - \mu) \end{pmatrix}$, and $H_{2,2} = \begin{pmatrix} (\epsilon - \mu) & \Delta e^{i \phi_2} \\ \Delta e^{-i \phi_2} & -(\epsilon - \mu) \end{pmatrix}$, and the off-diagonal components are of the form $H_{1,2} = H_{2,1} =\begin{pmatrix}  M & 0 \\ 0 & -M \end{pmatrix}$.

With this, we must now crucially note that the broadening matrices are not of the block diagonal form, and one has the elements $\Gamma_{\alpha}^{eh (he)}$ denoting off-diagonal elements in Nambu-space. At equilibrium, with $f_L(E) = f_R(E) = f(E)$, the current operator yields a term that depends only on $f(E)$. This term is the Josephson current, and it is non-zero only when the phase difference $\phi = \phi_1-\phi_2$ is non-zero. By directly applying the current formula above, we obtain the CPR for the SIS system plotted in Fig.~\ref{fig11}(d), which clearly shows the expected sinusoidal CPR variation.

\subsection{S-N-S structures}
\begin{figure}[b!]
\centering
\includegraphics[width=5.5in]{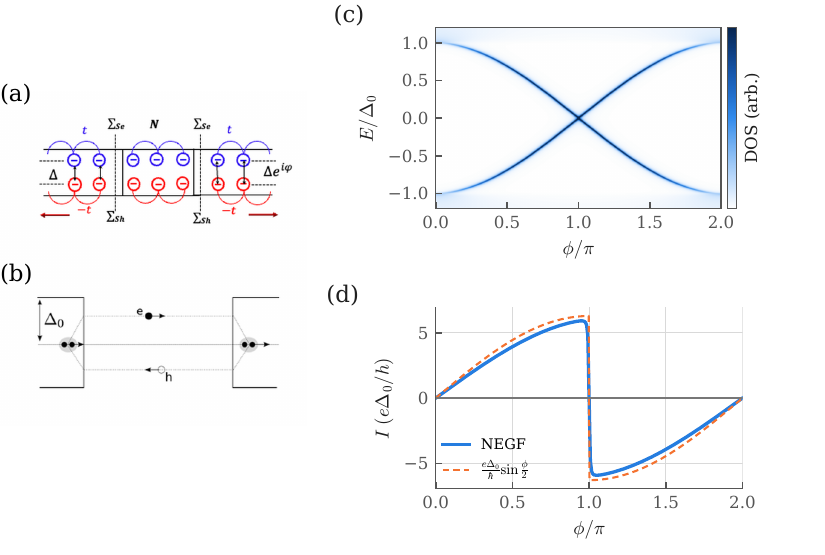}
\caption{The SNS system. (a) A ``normal'' conducting segment is sandwiched between two superconductors. The NEGF calculation now entails the inclusion of the normal region via the appropriate lattice model. (b) In this case, Andreev processes will dominate. Due to the normal region being ``bound'' between the superconductors, the Andreev processes happen at specific resonances called Andreev bound states. (c) These resonances shift with the application of a phase gradient, as seen in the density of states of the normal region (four sites, $\Delta_0 = 0.02t$), resulting in (d) a highly non-sinusoidal current-phase relationship. The dashed line in (d) is the Kulik-Omelyanchuk short-junction result $I=(e\Delta_0/\hbar)\sin(\phi/2)$ \cite{Kulik_Omelyanchuk,Beenakker_QPC}, the $T_n=1$ limit of the Beenakker formula \eqref{eq:Beenakker}. Andreev bound states play a fundamental role in superconducting hybrid setups.}
\label{fig12}
\end{figure}
The next step is to introduce a normal region between two superconductors, the SNS system. The normal region now has available states and the superconductors are not tunnel coupled anymore, and thereby the presence of ABS will affect the CPR. Here, we need a ``device region'' and hence we can calculate the currents at the contacts by noting that \eqref{b10} can be rewritten as
\begin{align}
I_{op} &= \frac{ie}{h}\left(\mathcal{H}G^{n} - G^{n}\mathcal{H}\right) \label{hopping}\\
      &= \frac{ie}{h}\left(G\Sigma_{\alpha}^{in} - \Sigma_{\alpha}^{in}G^{\dagger}-\Sigma_{\alpha}G^n+G^n\Sigma_{\alpha}^{\dagger}\right).\label{contact}
\end{align}
It is worth noting that \eqref{hopping} can be used if one decides to calculate the currents between two lattice points, and \eqref{contact} can be used to evaluate currents at either contact $\alpha$. The energy-resolved current can be rewritten as
\begin{equation}
    J(E) = \mathbf{Tr}(I_{op}\tau_z),
\end{equation}
and the total current is then evaluated by integrating this energy-resolved current,
\begin{equation}
    I(\phi) =  \int_{-\infty}^{\infty} J(E)\, dE.
\end{equation}
The energy-resolved current at contact $\alpha$ is given by
\begin{equation}
    J_{\alpha}(E) = \frac{2e}{h}\mathbf{Tr}\left[\mathbf{Re}\left( i G^n(E)\Sigma_{\alpha}^{\dagger}(E) + i G(E)\Sigma_{\alpha}^{in}(E) \right)\tau_z\right].
    \end{equation}
Substituting $G^n = Af$ and $\Sigma_{\alpha}^{in} = \Gamma_{\alpha} f$, which hold at equilibrium, this simplifies to
\begin{equation}
    J_{\alpha}(E) = \frac{2e}{h}f(E)\mathbf{Tr}\left[\mathbf{Re}\left( G^{\dagger}(E)\Sigma_{\alpha}^{\dagger}(E)-G(E)\Sigma_{\alpha}(E) \right)\tau_z\right].
\end{equation}
We can now set up the calculation following Fig.~\ref{fig12}(a), in which the Hamiltonian comprises the normal region, using the standard BdG Hamiltonian, with the pairing terms $\Delta$ set to zero. Once again, the Josephson currents arise simply due to the off-diagonal terms in the self energies and are non-zero only when the phases at the two contacts are different.

Now, considering the normal region and calculating the currents, we find that the CPR is no longer sinusoidal. In the case of a simple normal conducting region, as sketched in Fig.~\ref{fig12}(b), the Andreev processes at the two N-S interfaces bind electrons and holes into ABSs in the sub-gap region. For a junction much shorter than the superconducting coherence length, with transmission eigenvalues $T_n$ of the normal region, Beenakker and van Houten showed that each channel contributes one pair of ABSs at the energies \cite{Beenakker_QPC,Beenakker_UCF}
\begin{equation}
E_n(\phi) = \pm \Delta_0 \sqrt{1 - T_n \sin^2(\phi/2)},
\label{eq:ABS}
\end{equation}
whose positions change with the phase difference, as seen in Fig.~\ref{fig12}(c). Each bound state carries a current proportional to $\partial E_n/\partial \phi$, and summing over the occupied states gives the Beenakker formula for the CPR \cite{Beenakker_UCF}
\begin{equation}
I(\phi) = \frac{e\Delta_0}{2\hbar} \sum_n \frac{T_n \sin\phi}{\sqrt{1-T_n\sin^2(\phi/2)}} \tanh\left(\frac{E_n(\phi)}{2k_BT}\right),
\label{eq:Beenakker}
\end{equation}
where $E_n(\phi)$ denotes the positive root of \eqref{eq:ABS}. In the tunneling limit, $T_n \ll 1$, and at $T \rightarrow 0$, \eqref{eq:Beenakker} reduces to the sinusoidal CPR of the SIS junction with the Ambegaokar-Baratoff critical current \cite{Ambegaokar_Baratoff}, $I_c = \pi T_N e\Delta_0/h$ for a single channel, which is the value our SIS calculation reproduces in Fig.~\ref{fig11}(d). Our four-site normal region, on the other hand, is a single fully transparent channel, $T_n=1$, that lies well within the short-junction limit. The ABS energies $\pm \Delta_0 \cos(\phi/2)$ then cross zero at $\phi=\pi$, where the ground-state energy has a derivative discontinuity, and \eqref{eq:Beenakker} reduces to the Kulik-Omelyanchuk result \cite{Kulik_Omelyanchuk,Beenakker_QPC}, $I(\phi) = (e\Delta_0/\hbar)\sin(\phi/2)$ for $0<\phi<\pi$. This leads to the saw-tooth-like CPR plotted in Fig.~\ref{fig12}(d), which agrees closely with the NEGF calculation.

With this starting point, it is clear that the translation of the ABS positions with phase forms a new spectroscopic probe \cite{Praveen} of the sub-gap states. This method is also used to distinguish topological superconductivity, in which a dc Josephson effect with a periodicity of $4 \pi$ is supposed to be observed. Furthermore, the CPR can also be tracked as a function of the applied magnetic field, with a phase slip \cite{Shabani} at the topological phase transition. The phase bias is also a powerful handle beyond the CPR itself. Belzig and co-workers developed the quasiclassical Green's function description of phase-biased proximity structures \cite{Belzig_quasiclassics}, and extended the Keldysh-Green's function method to obtain the full counting statistics of charge transfer between phase-biased superconductors, which reveals how the supercurrent carried by the ABSs is transferred \cite{Belzig_FCS}. More recently, in multiterminal Josephson junctions, where the independent superconducting phases act as synthetic dimensions, they showed that the quantum geometric tensor of the Andreev states can be extracted by microwave spectroscopy \cite{Klees_QGT}, and that such systems can host a nontrivial second Chern number and a non-Abelian Berry phase \cite{Weisbrich_Chern}. Finally, there are many exciting opportunities in the realm of SNS systems, especially in fields related to ferromagnetic-superconducting hybrid systems, a topic which we have not addressed here.

A particularly active recent development is the Josephson diode effect, in which a junction supports a larger dissipationless supercurrent in one direction than in the other, making it the superconducting analog of a semiconductor diode \cite{Nadeem_review}. Following the observation of a superconducting diode effect in a noncentrosymmetric superlattice \cite{Ando_SDE}, non-reciprocal supercurrents were reported in arrays of InAs-Al Josephson junctions with strong spin-orbit coupling under an in-plane magnetic field \cite{Baumgartner_JDE}, in junctions based on the type-II Dirac semimetal NiTe$_2$, where the effect was attributed to finite-momentum Cooper pairing \cite{Pal_JDE}, and even without an applied magnetic field in NbSe$_2$/Nb$_3$Br$_8$/NbSe$_2$ van der Waals heterostructures \cite{Wu_JDE}. The CPR framework developed above makes the underlying requirement transparent. A diode effect requires the simultaneous breaking of inversion and time-reversal symmetries, so that $I(\phi) \neq -I(-\phi)$, together with a non-sinusoidal CPR, such that the maximum and the minimum of $I(\phi)$ differ in magnitude. The degree of non-reciprocity is typically quantified by the diode efficiency $\eta = (I_c^{+} - |I_c^{-}|)/(I_c^{+} + |I_c^{-}|)$, where $I_c^{\pm}$ are the critical currents in the two directions. Theoretically, a universal mechanism based on finite Cooper-pair momentum has been identified in short junctions \cite{Davydova_JDE}, and it has been shown that interferometers built from ABS or quantum-dot Josephson junctions, which are not diodes themselves but possess non-sinusoidal CPRs, can act as highly tunable Josephson diodes \cite{Souto_JDE}. Since the Rashba nanowire of Sec.~\ref{sec:voltage} already contains spin-orbit coupling and a Zeeman field, and the BdG-NEGF current formula of \eqref{contact} gives the full CPR without assuming a sinusoidal form, the formalism presented here offers a natural starting point for simulating such non-reciprocal Josephson devices.
\section{Hybrid structures of current interest and future directions}
\label{sec:hybrid}
So far we have worked with the NSN and SNS configurations of Fig.~\ref{fig2}, whose physics is contained in a single-particle BdG Hamiltonian and is therefore accessible to the BdG-NEGF machinery of Sec.~\ref{sec:negf}. As anticipated at the end of Sec.~\ref{sec:voltage}, the NSN setup can be extended to bring in new functionality. A notable recent development is hybrid nanowires flanked by quantum dots (QDs), whose discrete, gate-tunable levels act as energy filters for probing ABSs and MBSs \cite{CPS_Leo,Leo_QD,PRXQuantum.5.010323,YSR_1,wang2023triplet,zhang2026gate,parity_readout}. Similar configurations were proposed more than two decades ago for Cooper pair splitting (CPS) \cite{electronicentanglement1,electronicentanglement2,Bell_Thierry,Hakonen_PRB,Hao_next} and solid-state quantum teleportation \cite{teleport_Theirry}.

\begin{figure}[b!]
\centering
\includegraphics[width=5.5in]{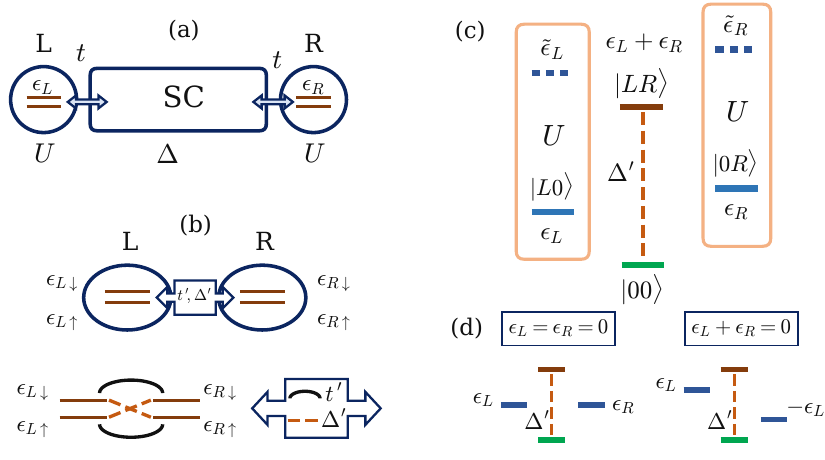}
\caption{The Fock space viewpoint for hybrid structures of current interest with quantum dots. (a) Coupling a superconducting region with two outer quantum dots as probes. The quantum dots have a strong Coulomb interaction $U$, ideally allowing for only one electron to be present at each dot. The parameter $t$ represents the connection between the superconducting element with a pairing potential $\Delta$ and the quantum dots. (b) Equivalent double quantum dot model, with an effective hopping $t'$ and an effective pairing $\Delta'$. (c) The Fock space viewpoint of the double quantum dot system. (d) (left) Example of the poor man's Majorana condition and (right) example of the Cooper pair splitting condition.}
\label{fig13}
\end{figure}
Figure~\ref{fig13}(a) sketches the device region; normal contacts (not shown) are attached to the outer QDs. A central superconducting segment with pairing potential $\Delta$, either a mesoscopic superconductor or a QD with proximity-induced superconductivity \cite{Leo_QD}, is tunnel coupled with amplitude $t$ to two outer QDs, each hosting a spin-degenerate level $\epsilon_{L(R)}$. Unlike the devices considered so far, the dots have a strong on-site Coulomb interaction $U$ that ideally allows at most one electron per dot.

Tuning the dot levels selects the sub-gap process mediated by the superconductor ``on demand'' \cite{bordin2024crossed}. Elastic co-tunneling (ECT) transfers an electron between the dots and is resonant when $\epsilon_L = \epsilon_R$, whereas CAR creates (or annihilates) one electron on each dot from a Cooper pair and is resonant when $\epsilon_L = -\epsilon_R$. These processes are the energy-resolved analogs of the direct and crossed Andreev transmissions $T_D$ and $T_{CAR}$ of \eqref{NSN_Andreev}. Integrating out the superconducting segment yields the effective double quantum dot (DQD) of Fig.~\ref{fig13}(b) \cite{eldridge2010superconducting,liu2022tunable}, in which an effective hopping $t'$ mediates ECT and an effective pairing $\Delta'$ mediates CAR. Both amplitudes arise from virtual processes through the sub-gap states of the central segment, so their ratio can be tuned with the gate on that segment \cite{liu2022tunable,bordin2023tunable,Leo_QD}. The DQD thus ``simulates'' a superconducting model Hamiltonian, and, in the spin-polarized limit discussed below, realizes a two-site Kitaev chain.

{\it Fock space viewpoint}: The charging energy $U$ is a many-body effect beyond the single-particle BdG description, so we describe the DQD in Fock space \cite{Muralidharan_2008}, as in Fig.~\ref{fig13}(c). For large $U$ the doubly occupied levels $\tilde{\epsilon}_{L(R)} = \epsilon_{L(R)}+U$ (dotted lines) lie outside the energy window, and three sectors remain: the empty state $|00\rangle$ (green); the one-particle states $|L0\rangle$ and $|0R\rangle$ (blue), coupled by inter-dot hopping; and the two-particle states $|LR\rangle$ (brown) with one electron on each dot and energy $\epsilon_L + \epsilon_R$. Superconductivity then needs no Bogoliubov transformation: the pairing simply couples the zero- and two-particle sectors (dashed line). For a conventional s-wave superconductor, the spin-conserving hopping and spin-singlet pairing give the DQD Hamiltonian
\begin{equation}
\hat{H}_{DQD}= \sum_{\substack{\alpha =L,R\\ \sigma= \uparrow, \downarrow}} \epsilon_{\alpha \sigma} \hat{n}_{\alpha \sigma} + \sum_{\sigma = \uparrow, \downarrow} \left( t' \hat{c}^{\dagger}_{L \sigma } \hat{c}_{R \sigma} + {\rm h.c.} \right ) + \left [\Delta' \left( \hat{c}^{\dagger}_{L \uparrow } \hat{c}^{\dagger}_{R \downarrow} - \hat{c}^{\dagger}_{L \downarrow } \hat{c}^{\dagger}_{R \uparrow} \right) + {\rm h.c.} \right ] + \sum_{\alpha=L,R} U_{\alpha} \hat{n}_{\alpha \uparrow} \hat{n}_{\alpha \downarrow},
\label{eq:DQD}
\end{equation}
where $U_{\alpha}$ is the on-site Coulomb energy of dot $\alpha$. Two current paradigms emerge from this model in two different limits, as illustrated in Fig.~\ref{fig13}(d).

{\it Cooper pair splitter}: The first is the Cooper pair splitter (CPS) \cite{Cao_APL,Flindt_1,Flindt_2,Flindt_3,Flindt_4,Hakonen_PRB,Splitter_Hakonen,wang2023triplet}, proposed more than two decades ago \cite{electronicentanglement1,electronicentanglement2} as a source of spin-entangled electrons and a platform for electronic analogs \cite{jonckheerePRB2017} of Hanbury Brown-Twiss experiments \cite{HBT_1,HBT_2}. It was first realized in InAs-nanowire and carbon-nanotube double dots \cite{hofstetter2009cooper,herrmann2010carbon}, with splitting efficiencies later approaching unity \cite{schindele2012near}. Here spin is essential and $U$ is large. The singlet pairing in \eqref{eq:DQD} couples $|00\rangle$ only to the inter-dot singlet $|S\rangle = (|L\!\uparrow, R\!\downarrow\rangle - |L\!\downarrow, R\!\uparrow\rangle)/\sqrt{2}$, with amplitude $\sqrt{2}\Delta'$, while the triplet states are decoupled. The even-parity ground state is therefore $| \Psi \rangle = u | 00 \rangle + v |S\rangle$, with energies
\begin{equation}
E^{S}_{\pm} = \frac{\epsilon_L + \epsilon_R}{2} \pm \sqrt{ \left( \frac{\epsilon_L + \epsilon_R}{2} \right)^2 + 2|\Delta'| ^2},
\label{eq:CPS_energies}
\end{equation}
and $u$, $v$ set by $\epsilon_L + \epsilon_R$ and $\Delta'$. For antisymmetric detuning, $\epsilon_L + \epsilon_R =0$, as shown in the right panel of Fig.~\ref{fig13}(d), $|00\rangle$ and $|S\rangle$ are degenerate and maximally mixed, $|u| = |v|$: this is the CAR resonance. The one-particle levels are then off resonance (for $\epsilon_L \neq 0$), suppressing ECT, so a Cooper pair is split into a spin-singlet pair of electrons on different dots; the charging energy prevents both from entering the same dot. With each dot coupled to its own drain, the two electrons leave through different leads, and their nonlocal correlations can be probed through current cross-correlations \cite{Bell_Thierry,Chevalier,Flindt_2}.

{\it Poor man's Majoranas}: The second paradigm is the poor man's Majorana (PMM) in the minimal Kitaev chain (MKC) \cite{leijnse2012parity,sau2012realizing,Subgap_Aguado,Leo_QD}, which requires a different limit. A strong Zeeman field splits each dot level so that only one spin species per dot lies in the energy window. Singlet CAR between such spin-polarized levels would vanish; Rashba spin-orbit coupling in the hybrid segment, however, rotates the spin of tunneling electrons and enables an equal-spin CAR amplitude $\Delta'$, alongside spin-conserving ECT $t'$ \cite{leijnse2012parity,liu2022tunable,bordin2023tunable,Leo_QD}. Each dot then hosts a single spinless fermion, double occupation is excluded by the Pauli principle rather than by $U$, and in the basis $|00\rangle$, $|10\rangle$, $|01\rangle$, $|11\rangle$ the effective Hamiltonian is exactly
\begin{equation}
H_{MKC}= \begin{pmatrix} 0 & 0 & 0 & \Delta' \\ 0 & \epsilon_L & t'  & 0 \\ 0 & t' & \epsilon_R &0 \\ \left(\Delta' \right)^* & 0 & 0 & \epsilon_L + \epsilon_R  \end{pmatrix}.
\label{eq:DQD_matrix}
\end{equation}
This is the Kitaev chain \eqref{eq:Kitaev_Chain} \cite{Kitaev} with $N=2$ sites, up to sign conventions. It is block diagonal in the odd- (one-particle) and even-parity (zero- and two-particle) sectors, with eigen-energies
\begin{equation}
E_{\pm} = \frac{\epsilon_L + \epsilon_R}{2} \pm \sqrt{ \left({\frac{\epsilon_L - \epsilon_R}{2}}\right )^2 + t'^2}, \qquad E^{02}_{\pm} = \frac{\epsilon_L + \epsilon_R}{2} \pm \sqrt{ \left( \frac{\epsilon_L + \epsilon_R}{2} \right)^2 + |\Delta'| ^2}.
\label{eq:DQD_energies}
\end{equation}
At $\mu_F = 0$ and $t = \Delta$, the Kitaev chain hosts Majoranas perfectly localized on its end sites, even for two sites. The MKC reaches this ``sweet spot'' for $\epsilon_L = \epsilon_R = 0$ and $|t'| = |\Delta'|$, as shown in the left panel of Fig.~\ref{fig13}(d). Then \eqref{eq:DQD_energies} gives $E_{\pm} = \pm |t'|$ and $E^{02}_{\pm} = \pm |\Delta'|$, so the lowest odd- and even-parity states are degenerate. Physically, pairs are made or broken (CAR) with the same amplitude as electrons hop between the dots (ECT). This ground-state degeneracy between fermion parities, with one Majorana on each dot, is the hallmark of the PMM: adding or removing an electron costs no energy, giving a zero-bias conductance peak on either dot, as for the extended chain in Fig.~\ref{fig8}. PMMs are not topologically protected, but they enjoy partial protection: a mismatch $|t'| \neq |\Delta'|$ splits the degeneracy linearly, whereas a common detuning $\epsilon_L = \epsilon_R = \epsilon$ splits it only quadratically, by $\approx \epsilon^2/2|\Delta'|$. Such sweet spots are under intense study, both theoretically \cite{tsintzis2022creating,Klinovaja,Klinovaja_2,Sweetspot_Leijnse} and experimentally \cite{Leo_QD,tenhaaf2024two,YSR_1,parity_readout,zhang2026gate}, including in longer chains \cite{bordin2025enhanced}, together with measures of Majorana purity \cite{Quality_Leijnse,Floating_Leijnse,PRXQuantum.5.010323}.

Transport in these setups requires a formalism that handles strong interactions. For weak coupling to contacts, and without other competing degrees of freedom, the standard choice is the master equation \cite{Carlo,Thierry_ME,Muralidharan_2008,Grifoni_2,Pfaller,Miller,leijnse2012parity,samuelson2024minimal}, one of the classes of quantum master equation (QME) approaches, which work directly in Fock space. Although the Fock space grows as $2^N$ for $N$ one-particle levels, a reduced Fock space such as the ones above usually suffices. The QME complements the BdG-NEGF approach \cite{Timm}: NEGF treats coherence and arbitrary contact coupling exactly in the non-interacting limit, while interactions enter only approximately through self energies; the QME treats interactions exactly but perturbatively in the contact coupling. Hierarchical expansions of the QME to higher orders in tunneling capture coherence and stronger coupling. Conversely, the spin-polarized MKC \eqref{eq:DQD_matrix} is a non-interacting two-site Kitaev chain, which the BdG-NEGF formalism of Sec.~\ref{sec:voltage} can simulate directly, providing a useful benchmark. Bridging these two limits will be important as QD-based hybrid devices develop.

\section{Conclusions and future outlook}
\label{sec:conclusions}
This tutorial has presented the minimal toolkit for NEGF-based modeling of quantum transport in superconducting hybrid systems. Starting from the BdG Hamiltonian in its standard, spinless (Kitaev) and 4-component (Rashba) Nambu representations, we showed how the NEGF equations, and in particular the current operator, must be adapted to Nambu space. Under voltage bias, this framework reproduces conductance doubling at an N-S interface, separates NSN transport into direct, local Andreev and crossed Andreev processes, and captures both the quantized Majorana zero-bias peak and the local and non-local signatures behind the topological gap protocol. Under phase bias, it yields the current-phase relationships of SIS and SNS junctions, the latter governed by phase-dispersing ABSs. Finally, QD-based hybrids with strong Coulomb interactions call for a Fock-space description complementary to BdG-NEGF.

Several directions remain open. Josephson signatures of MBSs are actively pursued: alongside the first NSN report of MBS signatures \cite{Mourik-2012}, an ac-Josephson-based detection was reported \cite{Rokhinson}, and we encourage the reader to simulate the SNS signatures of a topological nanowire with the tools of Sec.~\ref{sec:josephson}. SNS structures also underpin Josephson bolometry \cite{Bolometry}, Andreev spin qubits \cite{hays2021coherent,AS_Qubits} and interferometric devices. Modeling the ac Josephson effect, where different energies become coupled, requires a Floquet-NEGF extension \cite{cayao2017hybrid,Photo_Thierry}.

A second direction is to go beyond conductance. Noise and current-correlation spectroscopy \cite{buttiker1992scattering,anantram1996current,electronicentanglement1,Bell_Thierry,teleport_Theirry,patnaik} can probe solid-state entanglement, as in the Cooper pair splitters of Sec.~\ref{sec:hybrid}, and the non-local character of MBSs and PMMs \cite{Flindt_4,patnaik}, with time-dependent \cite{Flindt_1,Flindt_2,Flindt_3,Tuovinen_2016,patnaik} and frequency-resolved characterizations of current fluctuations still to be developed.

Further opportunities lie at the interfaces with other fields: superconducting spintronics \cite{Sup_Spintronics}, where spin-dependent Andreev processes and triplet pairing could enable new quantum technologies; realistic models of 2D materials in superconducting hybrids; and combined NEGF-QME approaches for interacting QD devices. Finally, once MBSs are conclusively detected, their manipulation for topological quantum computing through fusion and braiding \cite{Aasen-2016,Hao_next} will call for time-dependent transport modeling. We hope that this tutorial provides the impetus to explore these opportunities with the NEGF methodology.

\begin{acknowledgments}
The author BM is indebted to Thierry Martin, Pertti Hakonen, Kaveh Gharavi, Jonathan Baugh, Ashwin Tulapurkar and Himadri Dhar for many insights and discussions. The author BM also acknowledges several students and collaborators who have worked on various projects related to superconducting hybrid systems since 2016. The authors thank Shrushti Tapar and Rohit Kumar for helping to draw the figures and type the document. The author BM acknowledges funding from the Department of Science and Technology (DST), Government of India, under the National Quantum Mission, through Grant No. DST/QTC/NQM/QMD/2024/4, and the Inani Chair Professorship fund, through Grant No. DO/2024-INAN/001-001.
\end{acknowledgments}

\bibliography{references}

\end{document}